\documentclass[pdflatex,sn-mathphys-num,iicol]{sn-jnl}

\usepackage{graphicx}
\usepackage{amsmath,amssymb,amsfonts}
\usepackage{booktabs}
\RequirePackage{graphicx}
\usepackage{lineno}
\usepackage[numbers]{natbib}
\usepackage{enumitem}
\usepackage{amsmath}
\usepackage{textcomp}
\usepackage{siunitx}
\usepackage{textgreek}
\usepackage{hyperref}
\usepackage{amssymb}
\usepackage{tabularx}
\usepackage{placeins}
\usepackage{cuted}
\begin{document}

\title[]{\boldmath Design, Construction, and Initial Performance of the OSIRIS Detector Hardware for JUNO}

\author*[42]{Oliver Pilarczyk}\email{opilarczyk@uni-mainz.de}
\author[5]{Narongkiat Rodphai}
\author[45]{Tobias Sterr}
\author[40,67]{Moritz Cornelius Vollbrecht}
\author[5]{Zhimin Wang}
\author[34]{Timo Ahola}
\author[13]{Fengpeng An}
\author[64]{Costas Andreopoulos}
\author[46]{Giuseppe Andronico}
\author[58]{Nikolay Anfimov}

% ...
\affil[5]{Institute of High Energy Physics, Beijing, China}
% ...
\affil[13]{Sun Yat-sen University, Guangzhou, China}
% ...
\affil[34]{University of Jyvaskyla, Department of Physics, Jyvaskyla, Finland}
% ...
\affil[40]{III. Physikalisches Institut B, RWTH Aachen University, Aachen, Germany}
% ...
\affil[42]{Institute of Physics and EC PRISMA$^+$, Johannes Gutenberg Universit\"{a}t Mainz, Mainz, Germany}
% ...
\affil[45]{Eberhard Karls Universit\"{a}t T\"{u}bingen, Physikalisches Institut, T\"{u}bingen, Germany}
\affil[46]{INFN Catania and Dipartimento di Fisica e Astronomia dell Universit\`{a} di Catania, Catania, Italy}
% ...
\affil[58]{Joint Institute for Nuclear Research, Dubna, Russia}
% ...
\affil[64]{The University of Liverpool, Department of Physics, Oliver Lodge Laboratory, Oxford Str., Liverpool L69 7ZE, UK, United Kingdom}
% ...
\affil[67]{Forschungszentrum Jülich GmbH, Nuclear Physics Institute IKP-2, Jülich, Germany}

\maketitle
\clearpage
\abstract{Hier steht die Zusammenfassung (Abstract) des Artikels.}
The OSIRIS (Online Scintillator Internal Radioactivity Investigation System) pre-detector is an integral component of the liquid scintillator production and purification chain of the JUNO reactor neutrino experiment. Its primary purpose is to monitor the radiopurity and key optical properties of the liquid scintillator during the JUNO filling phase. This paper presents the design, layout, and implementation of the main components of the OSIRIS system. In addition to the detector itself, we describe the liquid handling infrastructure, the measures adopted to ensure ultra-low radioactive contamination, and key detector performance parameters, with particular emphasis on the achieved radioactive and cosmic muon background levels.

\section{Introduction}
The Jiangmen Underground Neutrino Observatory
(JUNO) is a state-of-the-art medium-baseline reactor neutrino experiment designed to determine the neutrino mass ordering and perform precision measurements of oscillation parameters~\cite{JUNO:2015zny,JUNO:2021vlw}. Its 20\,kton liquid scintillator (LS) detector requires ultra-low background conditions to achieve an energy resolution of 3\% at 1\,MeV of deposited energy~\cite{JUNO:2025fpc}. Even trace levels of radioactive contaminants such as $^{238}\mathrm{U}$, $^{232}\mathrm{Th}$, $^{14}\mathrm{C}$, and $^{210}\mathrm{Po}$ can compromise these goals, making stringent radiopurity control essential for both reactor and solar neutrino physics. In addition, the suppression of radon ingress and other airborne contaminants during filling is critical to maintain the required sensitivity.

To ensure compliance with JUNO's specifications, i.e.\ below $10^{-15}\,\mathrm{g/g}$ for U/Th, the LS undergoes a multi-stage purification process including distillation, alumina chromatography, water extraction, and nitrogen stripping before entering the central detector~\cite{JUNO:2020bcl,Abusleme:2021epjc}. The \emph{Online Scintillator Internal Radioactivity Investigation System} (OSIRIS) provides real-time monitoring of LS radiopurity and optical performance during this process~\cite{Abusleme:2021epjc, Vollbrecht:2023myb}. OSIRIS combines a 20\,m\textsuperscript{3} LS target with a shielded detection system optimized for identifying fast coincidence decays ($^{214}\mathrm{Bi}$--$^{214}\mathrm{Po}$ and $^{212}\mathrm{Bi}$--$^{212}\mathrm{Po}$) and single-event backgrounds such as $^{14}\mathrm{C}$ and $^{210}\mathrm{Po}$. The design of OSIRIS is inspired by the Borexino Counting Test Facility (CTF), a proven prototype for achieving ultra-low background radiopurity in LS~\cite{Borexino:1998vpm}. These measurements are essential for validating the purification chain and ensuring that only LS within the above specifications is transferred to the JUNO Central Detector. 

Depending on the amount of fresh LS added to the detection volume and measuring time, OSIRIS is able to provide short-term diagnostics and long-term validation of LS quality under conditions closely matching those of the main detector.

Beyond its primary role, OSIRIS also functions as a testbed for the large photomultiplier tubes (LPMTs) and read-out electronics used in JUNO, enabling system-level validation of PMT timing, gain calibration, and trigger logic under realistic operating conditions. This helped with the integration of hardware and software components for JUNO and preemptive identification of potential issues.

In the following sections, we detail the OSIRIS design, including mechanical structure, photodetection and electronics systems, calibration infrastructure, and the liquid and gas handling systems. We also summarize operational strategies and present initial performance results, demonstrating OSIRIS's role as a critical component in JUNO's effort to achieve unprecedented precision in neutrino physics.
\section{Layout of the OSIRIS facility}

To perform the required monitoring of background levels in the JUNO LS, OSIRIS is build as an in-filling-line detector. The idea is to do an measurement of radioactive contamination levels and identify possible deviations in scintillator light output or transparency. To this purpose, the OSIRIS detector employs a sizable volume of LS (20\,m\textsuperscript{3}), detecting the scintillation signals of radioactive decays. The overall layout of this facility is presented in Sect.~\ref{sec:detector_design}, while Sect.~\ref{sec:lhs_design} describes the general layout and functionality of the Liquid Handling System (LHS) that integrates OSIRIS to the JUNO filling and purification chain.

\begin{figure*}[t]
    \centering
    \includegraphics[width=\linewidth]{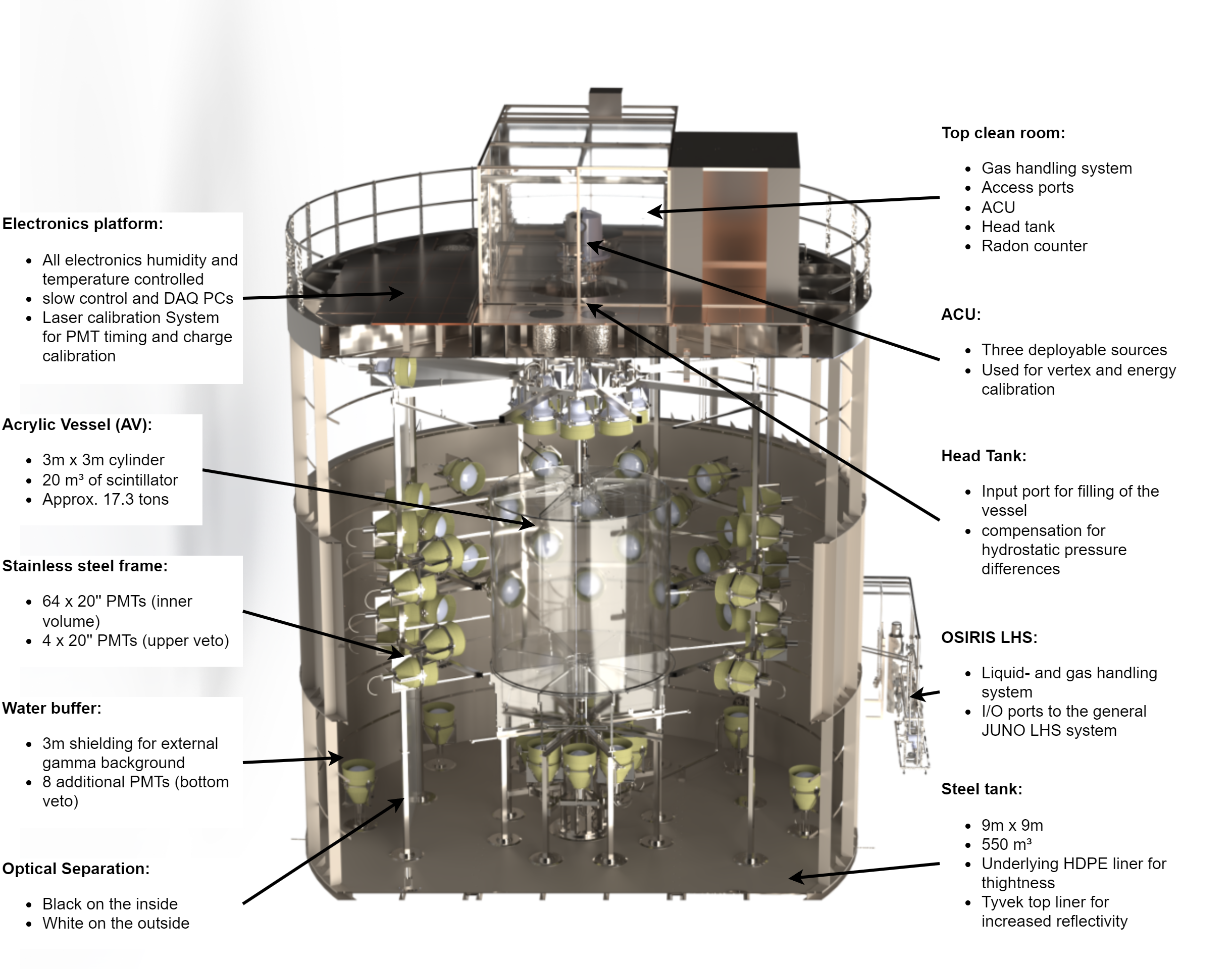}
    \caption{Layout of OSIRIS as installed in the underground liquid scintillator hall at JUNO. Not included is the temporary clear room on the bottom of OSIRIS which was used during the installation phase, as well as the several cabinets that have been installed on the electronics platform housing all electronics of OSIRIS.}
    \label{fig:osiris}
\end{figure*}

\subsection{OSIRIS detector design}
\label{sec:detector_design}
The basic layout is shown in Fig.~\ref{fig:osiris}. At its core is a cylindrical Acrylic Vessel (AV), 3\,m in height and diameter, with a capacity of 20\,m\textsuperscript{3} (approximately 17.3\,tons) of organic liquid scintillator (LS). The AV is supported by a steel frame and connected at the top and bottom to piping for scintillator exchange operations. Surrounding the AV is an outer cylindrical Water Tank (WT) with dimensions of 9\,m $\times$ 9\,m, filled with pure water (better $10^{-14}$\,g/g in U/Th) to provide shielding against external radiation and mechanical stability.

Inside the WT, an octagonal steel frame (8\,m high, 7\,m across) supports an array of 64 inward-facing large photomultiplier tubes (PMTs), a subsample taken from JUNO's MCP-based LPMTs~\cite{JelminiBeatrice2021CotJ}, which detect scintillation light from events within the LS volume. The geometrical coverage permits to collect approximately 225 photoelectrons (p.e.) per MeV of deposited energy. The frame also provides mounting points for the laser calibration system, used to calibrate PMT charge and timing response, as well as two cameras for detector monitoring. It also supports an array of thermometers and pressure sensors to track environmental conditions and temperature stratification in the tank (see below). The volume inside the steel frame is optically separated from the outer water region by plastic sheets. The outer water layer is instrumented with 12 PMTs that serve as an active muon Cherenkov veto.

Several auxiliary systems are arranged around the WT to support detector operation. The top lid of the tank hosts a top clean room that encloses the detector access ports. Main systems protected are the Head Tank that supports filling and hydrostatic pressure control, and an Automatic Calibration Unit (ACU) that allows deployment of radioactive sources into the AV via a dedicated pipe for energy and vertex calibration. The top lid also accommodates a platform with PMT and calibration electronics, slow-control systems, and DAQ PCs housed in climate-controlled cabinets. Adjacent to the ground-level access door of the WT, a second clean room was installed for construction and commissioning activities inside the tank. Finally, the Liquid Handling System (LHS) is located next to the WT, enabling filling, draining, and replacement of LS and water in the two tanks, as well as providing inert nitrogen blankets for all LS- and water-containing volumes.

\subsection{Filling and operation schemes}
\label{sec:lhs_design}
The operation of OSIRIS relies on the LHS, which enables the detector to function in several distinct modes:
\begin{enumerate}
    \item \textbf{Batch Mode}: Small quantities of LS, typically 3--5\,m\textsuperscript{3} (15--25\% of AV volume), are introduced into the vessel for rapid monitoring of LS quality.
    \item \textbf{Full Replacement Mode}: The entire LS volume (20\,m\textsuperscript{3}) is exchanged to allow measurements at maximum sensitivity.
    \item \textbf{Continuous Mode}: A steady stream of fresh LS is added from the top while older LS is simultaneously drained from the bottom of the acrylic vessel (AV).
    \item \textbf{Self-Circulation Mode}: LS is circulated internally for contaminant removal using filters or for assessing radon background levels within the LHS.
\end{enumerate}

To prevent the new LS mixing with the already contained liquid, all operating modes require the maintenance of stable horizontal temperature layers inside the AV. Warm LS is introduced at the top to suppress convective mixing between layers. The resulting vertical temperature profile can either exhibit a sharp step of 2\,\textdegree{}C or more in case of a batch refill, or a smooth gradient across the full height of the AV during continuous operation.

\begin{figure*}[ht!]
    \centering
    \includegraphics[width=0.9\linewidth]{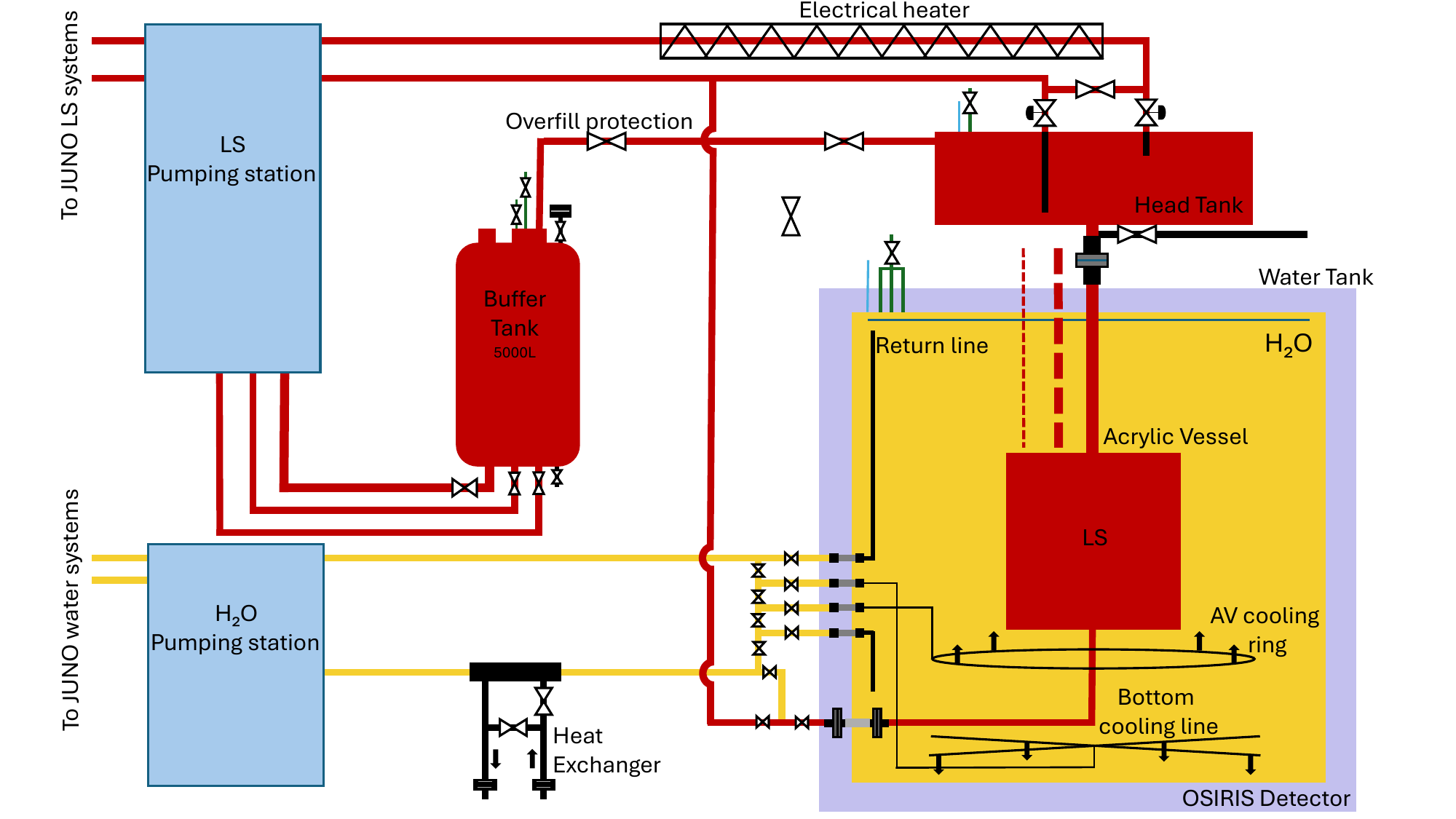}
    \caption{Layout of the OSIRIS Liquid Handling System (LHS) as described in Sect.~\ref{sec:lhs_design}.}
    \label{fig:lhs_layout}
\end{figure*}

The OSIRIS LHS is specifically designed to establish and preserve these gradients. A general layout of the system is shown in Fig.~\ref{fig:lhs_layout}. The {\bf scintillator system} of the LHS synchronizes inlet and outlet pumps to maintain a controlled flow or circulation of approximately 1\,m\textsuperscript{3}/h. A heating band mounted around the inlet pipe raises the LS temperature by typically 2--4\,\textdegree{}C before entry into the AV. The cylindrical shape of the AV facilitates the formation of horizontal layers, while diffusers at both inlet and outlet further support stratification. A Head Tank positioned slightly above the level of the top lid (center height about 45\,cm over the water level in the WT) helps to equalize hydrostatic pressure with the surrounding water.

The {\bf water system} of the LHS is engineered to maintain a continuous inflow of 1--3\,m\textsuperscript{3}/h from the \\JUNO High-Purity Water (HPW) and Ultra-High-\\Purity Water (UPW) systems. Cooled water from a heat exchanger enters at the bottom of the water tank (WT), while water warmed by the AV and PMTs rises to the top and is removed via an overflow pipe located just below the tank lid. Additional piping near the tank bottom and beneath the AV allows fine control of cooling power distribution. Both LS and water systems are equipped with extensive sensors to monitor flow rates, pressure, and temperature profiles.

Finally, the LHS is complemented by a {\bf nitrogen system} that serves several purposes. Before the initial filling, it has been used to flush the volumes of AV and WT with a high volume flux of $\sim$20\,m\textsuperscript{3}/h of pure nitrogen to remove oxygen and radon. While flushing the detector, all pneumatic valves on the exit line have been locked in "open-state" by directly connecting them to compressed air to make sure that even in a failure of the PLC, which would close the valves, they would stay open and no overpressure could build up inside the AV. During detector operation, an alternative distribution system is used to create inert gas buffers above all scintillator volumes (i.e. inside the Head Tank, and in the pipes leading to level measurement and calibration unit) as well as in the top region of the WT. The corresponding flux is about 10\,m\textsuperscript{3}/h. Finally, it provides a low flux of N$_{2}$ to induce buffer gas layers to numerous flanges, nitrogen-filled bags covering critical components (e.g., pumps and filters), and protective covers for all valves. In all cases, the gas system serves an essential role for minimizing the introduction of radon-related backgrounds in the scintillator volumes.

\section{Mechanical Structure}

\begin{figure*}[ht!]
    \centering
    \includegraphics[height=7cm]{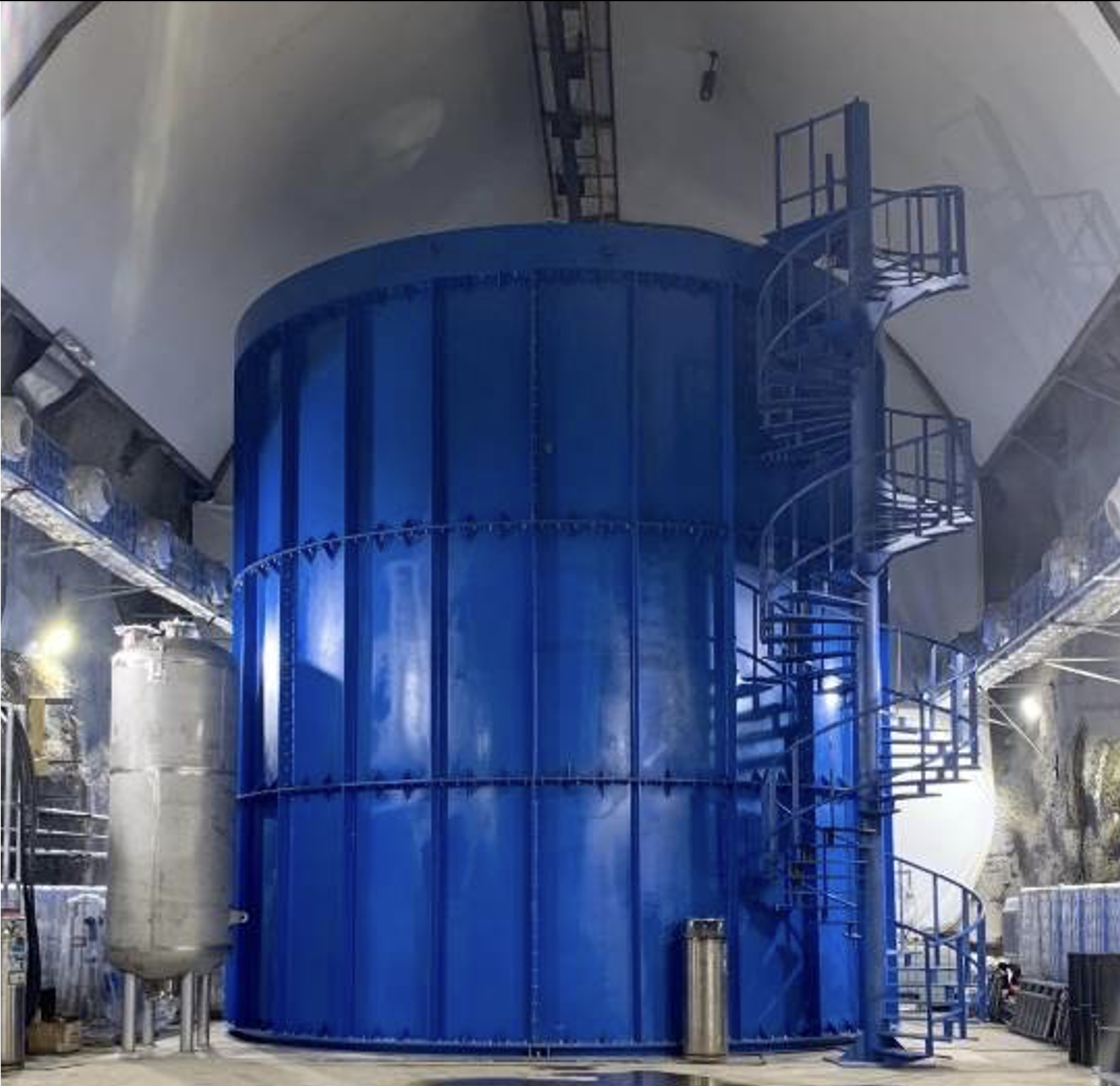}
    \hspace{1cm}
    \includegraphics[height=7cm]{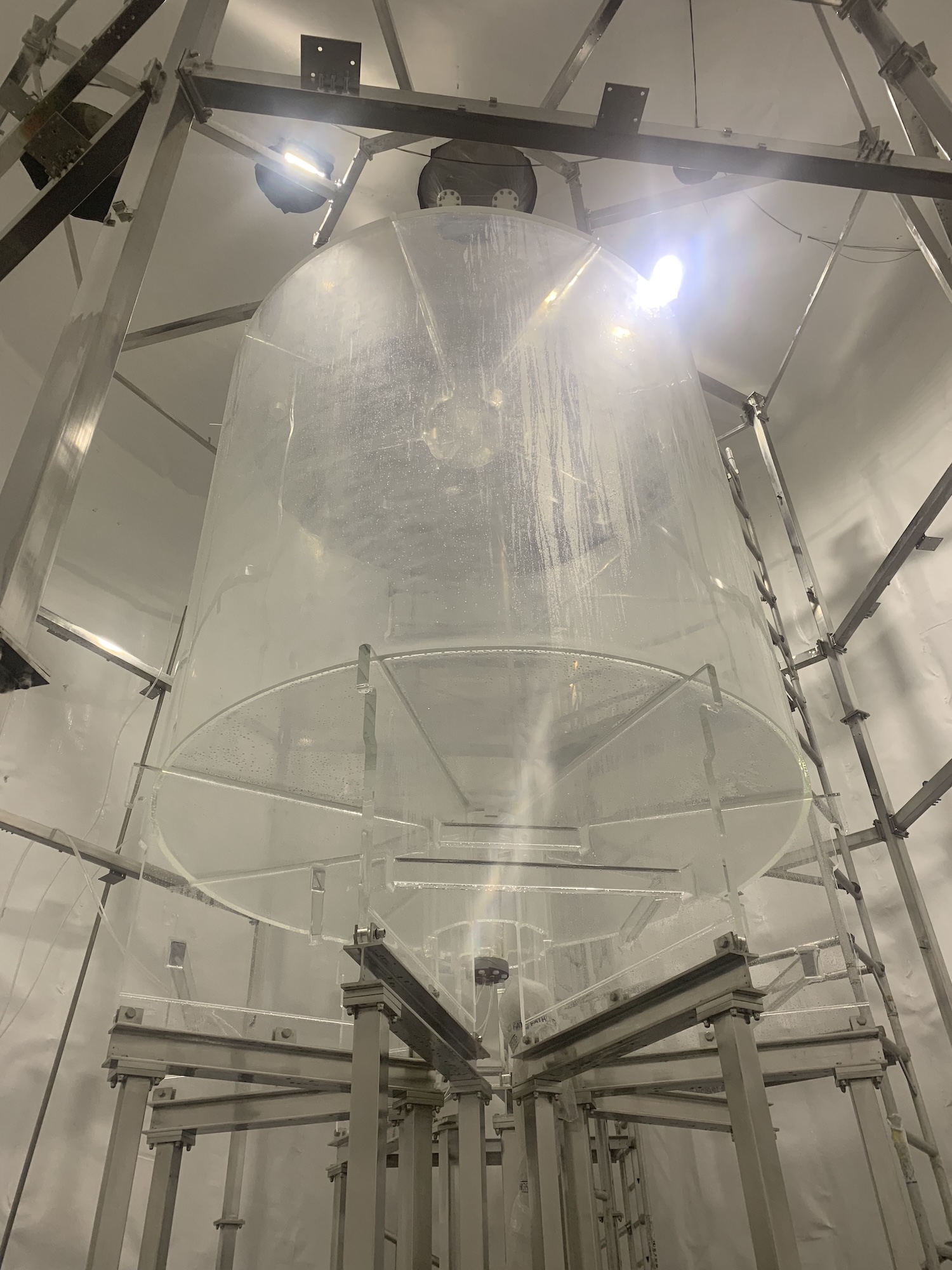}
    \caption{Mechanical structures of the OSIRIS detector. {\it Left panel:}
        water tank during construction, assembled from 20 bolted
        carbon-steel panels with a blue protective coating and a staircase
        providing access to the tank lid. {\it Right panel:} acrylic vessel
        for holding the scintillator, inner steel frame supporting the
        vessel, outer steel frame supporting the PMTs (not shown); inner
        walls are covered by HDPE liner for water and air tightness, with
        additional layer of highly-reflective Tyvek. Details in the text.}
    \label{fig:mechanics}
\end{figure*}

This section describes the basic mechanical structures of the OSIRIS detector,
including materials, design principles and quality control of the Acrylic
Vessel (AV) holding the liquid scintillator (Sect.~\ref{sec:av}), stainless
steel frame to support both AV and the PMTs (Sect.~\ref{sec:frame}), and outer
carbon steel tank to hold the shielding water (Sect.~\ref{sec:watertank}). The
basic components are displayed in Fig.~\ref{fig:mechanics}.

\subsection{Acrylic Vessel}
\label{sec:av}

\begin{figure*}[t!]
    \centering
    \includegraphics[height=7.5cm]{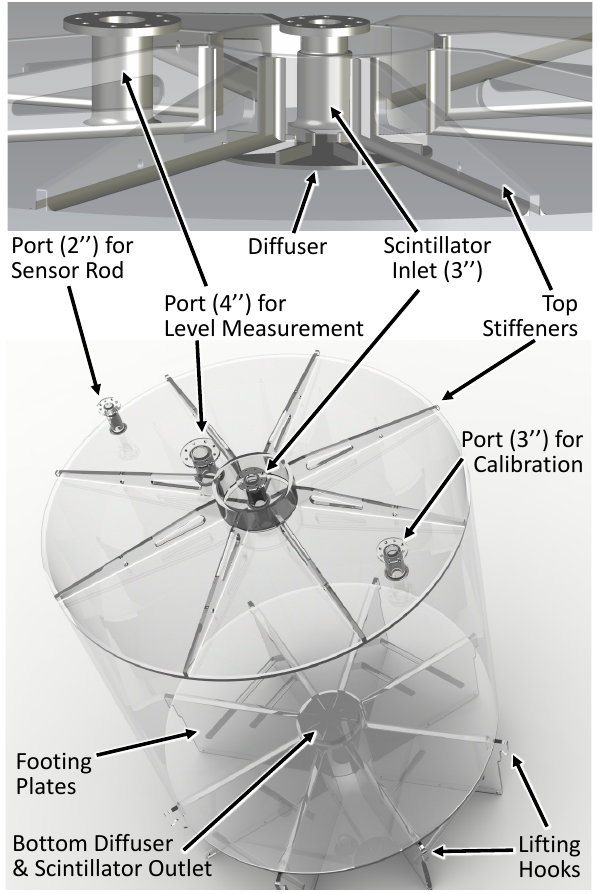}
    \hspace{0.5cm}
    \includegraphics[height=7.5cm]{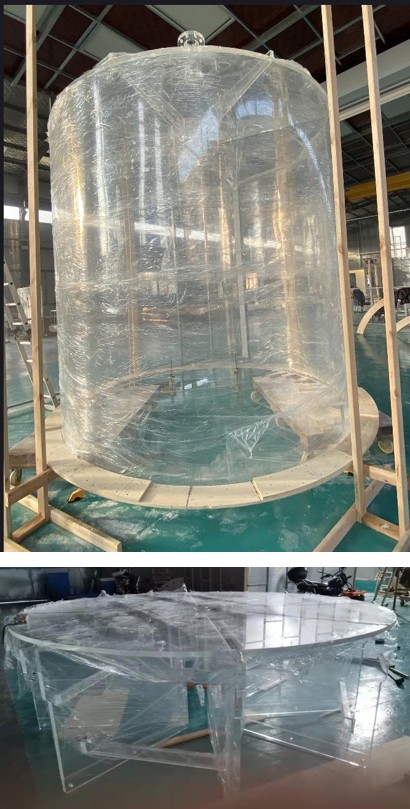}
    \hspace{0.5cm}
    \includegraphics[height=7.5cm]{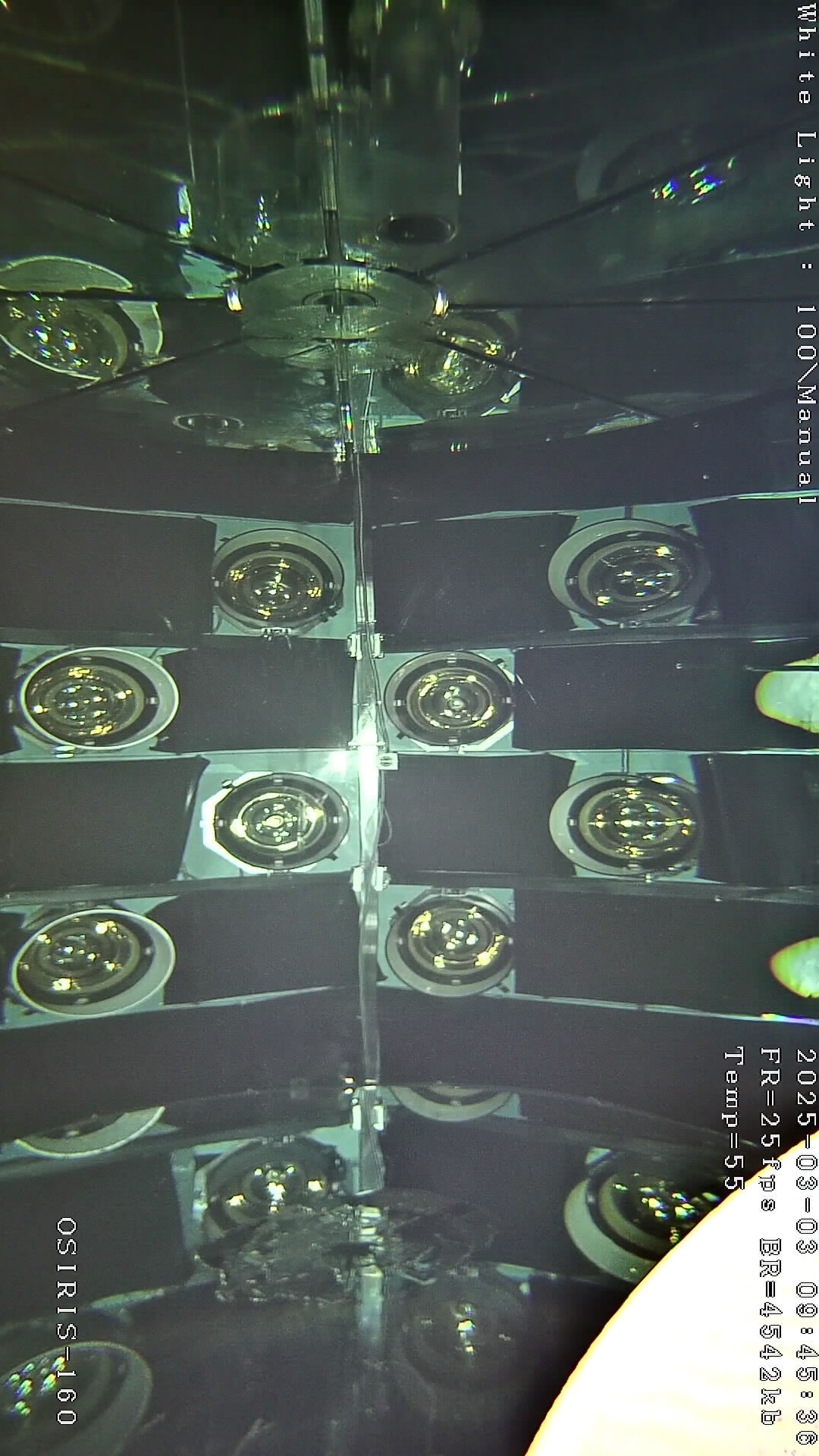}
    \caption{Mechanical structures of the OSIRIS AV: {\it Left:} Rendered
        image with labels for the main structures. {\it Center:} AV body and
        support structure during construction. {\it Right:} Inside view of
        the filled AV with PMTs and outer frame in the background.}
    \label{fig:AV-mechanics}
\end{figure*}

The central containment structure of the detector is an acrylic vessel (AV)
manufactured by Gold Aqua Acrylic Co., Ltd.~\cite{goldaqua}. The AV is a
cylindrical body with a height and diameter of 3\,m, fabricated from cast
acrylic sheets. The vessel wall has a nominal thickness of 3\,cm, while the
top lid is reinforced to 5\,cm. Dimensional tolerances were controlled to
approximately $\pm$1\,cm. Both the top and bottom plates are mechanically
strengthened by radial and concentric stiffener elements to ensure structural
integrity under load. The design was validated by finite element analysis
(FEA), confirming that the vessel can safely withstand an internal
overpressure of 30\,mbar (up to 50\,mbar for short periods) and liquid level
differences of up to 30\,cm between the inside and outside. The vessel is
supported at its lower end by eight acrylic fins, each 1\,m in height, which
transfer the weight to an inner stainless-steel support frame. These fins
incorporate rows of horizontal drillings to allow secure bolted attachment via
holders mounted on the frame. The bolts serve to counteract buoyancy forces
acting on the vessel when it is submerged in water during detector operation.
Fig.~\ref{fig:AV-mechanics} shows the vessel design including all secondary
components, the main AV components during production and the filled AV during
operation.

Special attention was devoted to minimizing radioactive contamination during
production. All processes---including gluing, polymerization, and thermal
tempering---were performed under quasi-clean-room conditions. Material
samples were taken at regular intervals to verify radio-purity of both bulk
and surface layers. A significant source of thorium was identified in the
polishing compound; consequently, only the exterior surface was polished.
Although the inner surface remained rougher, the optical impact is negligible
once the vessel is filled with liquid scintillator (LS), owing to the close
match of refractive indices between acrylic and LS. Prior to sealing the
vessel, the inner surfaces were repeatedly cleaned to remove residual
particulates.

Cleanliness was monitored by particle counting in rinse water, achieving
MIL-STD-50 compliance after final cleaning. Radiopurity was assessed by
inductively coupled plasma mass spectrometry (ICP-MS) following dry ashing
of samples. The measured concentrations were $0.39 \pm 0.16$\,ppt for
$^{238}$U, ($0.8 \pm 0.3$)\,ppt for $^{232}$Th, and ($8.3 \pm 1.0$)\,ppt for
$^{40}$K, meeting the experiment's stringent requirements \cite{icpms:2024}.

The AV incorporates four ISO-standard acrylic flan\-ge interfaces for connection
to stainless-steel piping: three on the top lid and one on the bottom. These
ports provide access for LS filling (3''), LS draining (3''), a laser level
monitoring system (4''), and a 2'' port originally used for a Teflon rod
equipped with thermometers and critical point sensors. The rod was later
removed after localized radon enhancement was observed. Each flange employs a
double Viton O-ring seal to ensure leak-tight coupling to the opposing
stainless-steel flanges.

To control LS flow during filling and draining, acrylic diffuser assemblies
were installed below the top inlet and above the bottom outlet. Each diffuser
consists of a 50\,cm diameter disc supported by radial acrylic bars of 5\,cm
height. These structures redirect vertical flow into the horizontal plane,
promoting stratification and reducing mixing between newly introduced and
existing LS layers. Spatial reconstruction of BiPo coincidences confirmed that
a fresh LS layer filled at the top and at elevated temperatures
($\Delta T\geq4\,^\circ$C) remained stable for several days.

\subsection{Stainless Steel Frame}
\label{sec:frame}

For mounting the inner detector hardware, a stainless steel frame was
realized, consisting of two concentric octagonal structures fabricated from
rectangular SUS316 profiles. The frame was produced and erected by FINE
company\footnote{China Construction Fifth Engineering Division Corp., Ltd.,
Changsha, China}. The inner frame carries the AV and the bottom PMTs, while
the outer frame supports the cylindrical enclosure, the upper PMTs, and the
top veto PMTs.

\begin{figure*}[t!]
    \centering
    \includegraphics[height=8cm]{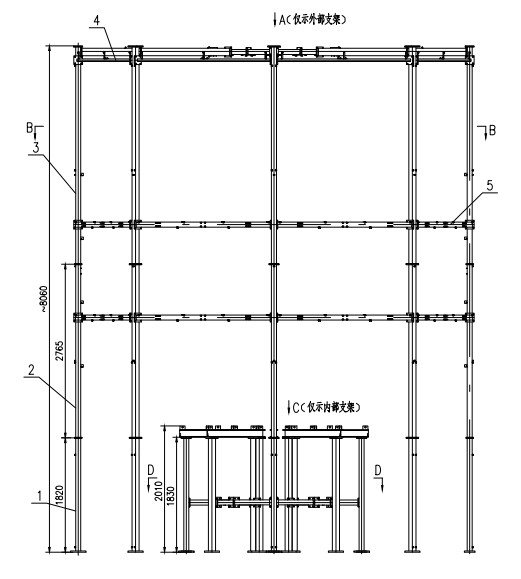}
    \hspace{1cm}
    \includegraphics[height=8cm]{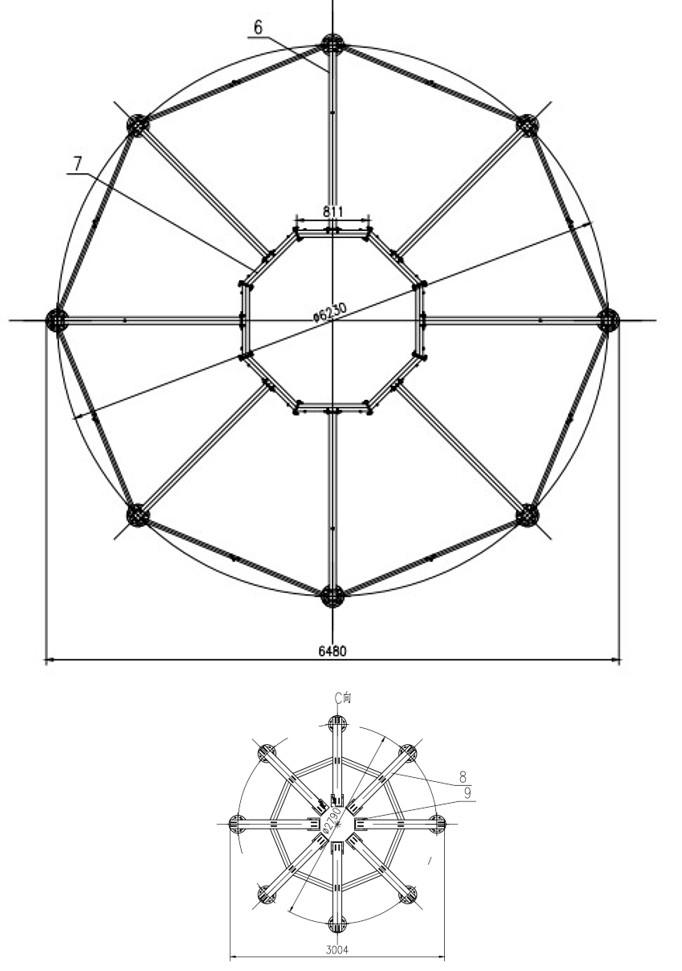}
    \caption{Mechanical drawing of the basic structure of the Stainless Steel
        Frame, supporting the AV, the PMTs and other scientific equipment.
        See text for details.}
    \label{fig:frame-mechanics}
\end{figure*}

The basic layout is shown in Fig.~\ref{fig:frame-mechanics}. Most profiles
measure $8\,\mathrm{cm} \times 8\,\mathrm{cm}$ and were limited to lengths
below $3\,\mathrm{m}$ to allow easy introduction and assembly inside the
water tank. Profiles are sealed by welded rectangular end plates to prevent
water ingress, and connections between profiles are realized using drill
holes in the end plates, using M12 stainless steel bolts and nuts. The eight
inner and outer base plates are 30\,cm diameter steel discs mounted to 16
anchor points on the tank floor (see below). The top of the inner frame is
formed by eight radial I-beams on which the AV fins are resting.

All steel components were mechanically polished to ensure long-term
compatibility with ultrapure water over a design lifetime exceeding ten
years. To minimize radioactive backgrounds, the steel was screened for
radiopurity using gamma spectroscopy on representative samples, requiring
concentrations below 20\,ppb for $^{238}$U and $^{232}$Th and below 1\,ppb
for $^{40}$K. These stringent limits guarantee that the frame's contribution
to the overall background budget remains negligible compared to the PMTs,
despite its higher mass, and that radon emanation into the water does not
pose a concern. Welding was performed using tungsten-free techniques to avoid
thorium contamination. Minor corrosion observed at some weld seams was
mitigated through passivation and, in rare cases, covered by waterproof and
radiopure epoxy coating.

The frame was designed to withstand two primary mechanical loads: the weight
of the AV and PMTs when the water tank is empty and their buoyant forces when
the tank is filled. An FEA was performed to verify structural integrity under
maximum load and lifting conditions.

Beyond structural support, the frame also serves as a mounting base for
auxiliary systems, including diffusers for the laser calibration system, two
CCD cameras for visual monitoring during filling and operation, an array of
thermometers, and an optical separation barrier. Temperature monitoring was
implemented using 12 sensors mounted directly on the frame and 16 additional
sensors attached to radial rods extending toward the AV surface. This sensor
array enabled studies of water temperature gradients and their influence on
liquid scintillator stratification and convection inside the AV.

The optical separation divides the water tank into an inner detection volume
and an outer veto region. It consists of black-and-white PET sheets, commonly
used in greenhouse applications, with the black side facing inward to
suppress reflections and preserve PMT hit patterns, and the white side facing
outward to enhance light collection for the muon veto. The isolation factor of
approximately 95\,\% was determined using Monte Carlo simulations; residual
light leakage, particularly during bright muon-induced events in the
scintillator, is observable, but does not interfere with the basic
functionality of the muon veto at lower visible energies.

Cable routing was integrated into the frame design: PMT cables, protected by
bellows, were fastened along the profiles using stainless steel cable ties.
They were guided upward and collected below two cable flanges on the top of
the outer frame before continuing vertically to the feed-throughs in the
blind flanges. The outer frame provides mounting positions for the 48 inner
mantle PMTs. Arranged in between, there are another 48 mounting points
currently unoccupied by PMTs, leaving room for a future upgrade to increase
the optical coverage.

\begin{figure*}[t!]
    \centering
    \includegraphics[width=\textwidth]{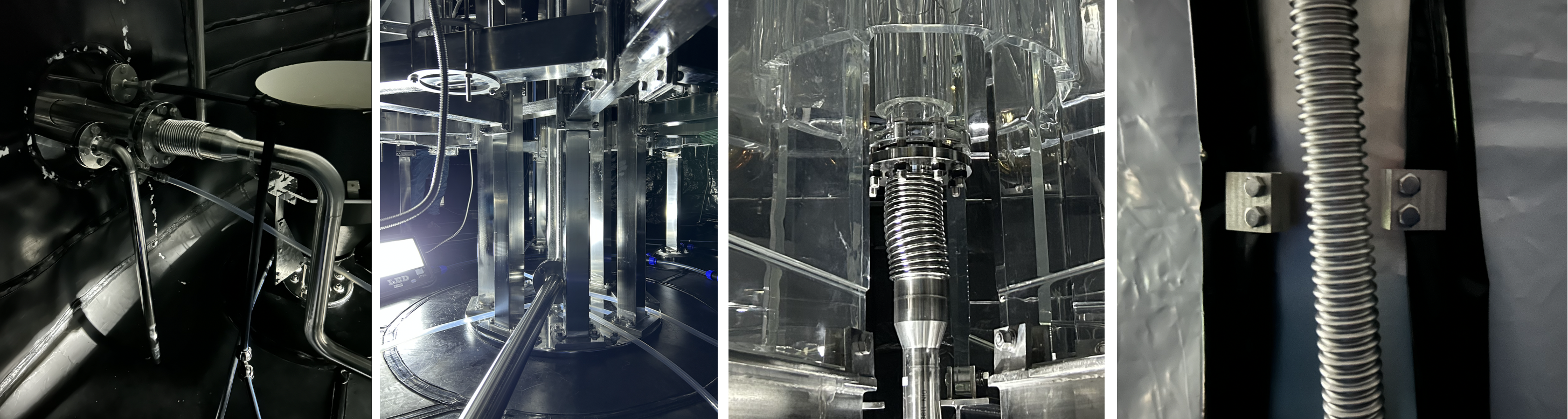}
    \caption{Details from inside the Water Tank. From left to right: side
        flange with individual feedthroughs for the LS and water
        circulation system; central bottom plate of inner steel frame with
        seal to black tank liner; lower scintillator outlet of the acrylic
        vessel, acrylic flange, steel flange, bellow for position adjustment
        and steel pipe; steel frame with PMT cable bellow and two clamps to
        hold PET sheets of optical separation. Details in the text.}
    \label{fig:inner_details}
\end{figure*}

Mounting points for PMTs, diffusers, and other devices were realized by
welding stainless steel plates with pre-drilled holes directly onto the
frame. Components were attached on-site using bolts and nuts via dedicated
holders or adapter plates. Details of the frame and further mechanical
mountings inside the Water Tank are displayed in Fig.~\ref{fig:inner_details}.

\subsection{Water Tank}
\label{sec:watertank}

\noindent The outermost Water Tank (WT) was designed and later on realized
by CITIC HIC company\footnote{CITIC Heavy Industries Co., Ltd. (CITIC HIC),
206 Jianshe Road, Jianxi District, Luoyang, Henan, China}. The tank is
constructed from bolted carbon steel plates. The cylindrical body is made
from 16\,mm strong steel plates, divided in 6 elements and again reinforced
by vertical and ring ribs. Top and bottom plates are based on 20\,mm strong
steel plates, divided into three sections and each featuring vertical ribs
for strengthening. With a height of 500\,mm they increase mechanical
stability. This design allows the tank to hold an additional weight of
10\,tons of roof structures. These are mostly mounted on a false floor that
covers most of the top surface. Most important installations are the Top
Clean Room covering all top ports into the WT and AV and the Electronics
Platform holding the electronics of PMTs and calibration systems, the DAQ
PCs, and a small stand used by on-site shifters. A spiral staircase is
attached to the side of the tank to reach the top area.

\begin{figure*}[t!]
    \centering
    \includegraphics[height=5cm]{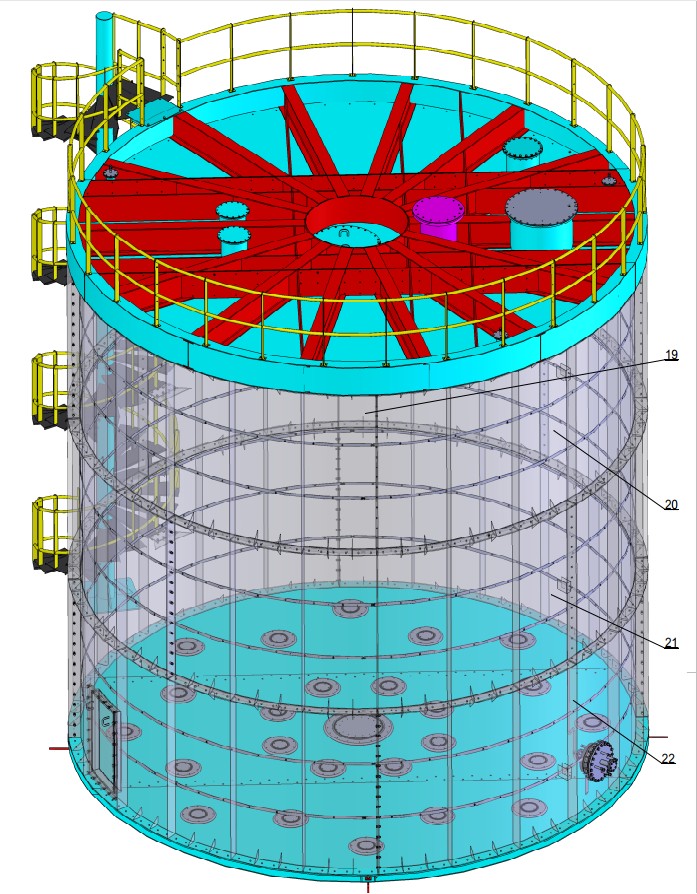}
    \hspace{0.2cm}
    \includegraphics[height=5cm]{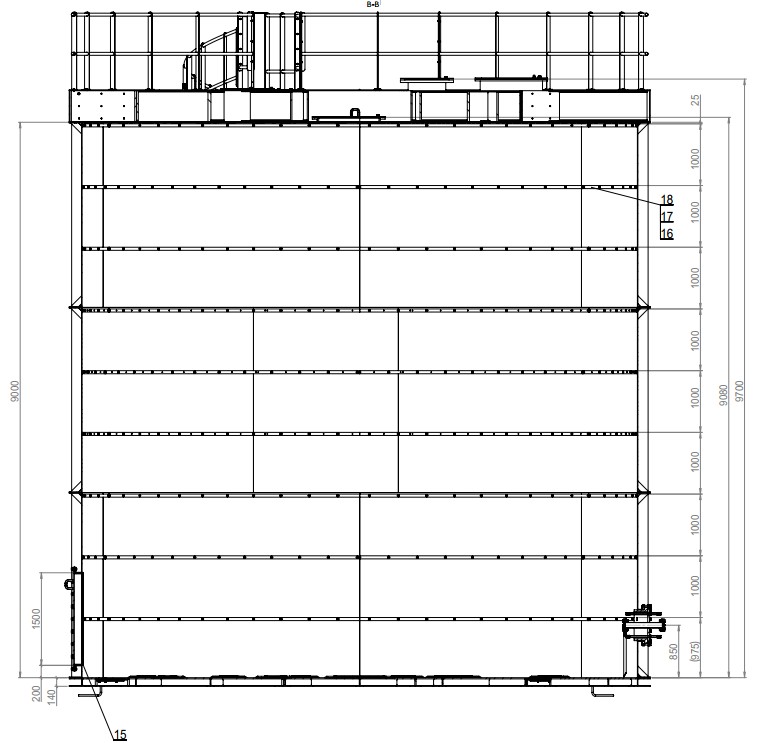}
    \hspace{0.2cm}
    \includegraphics[height=5cm]{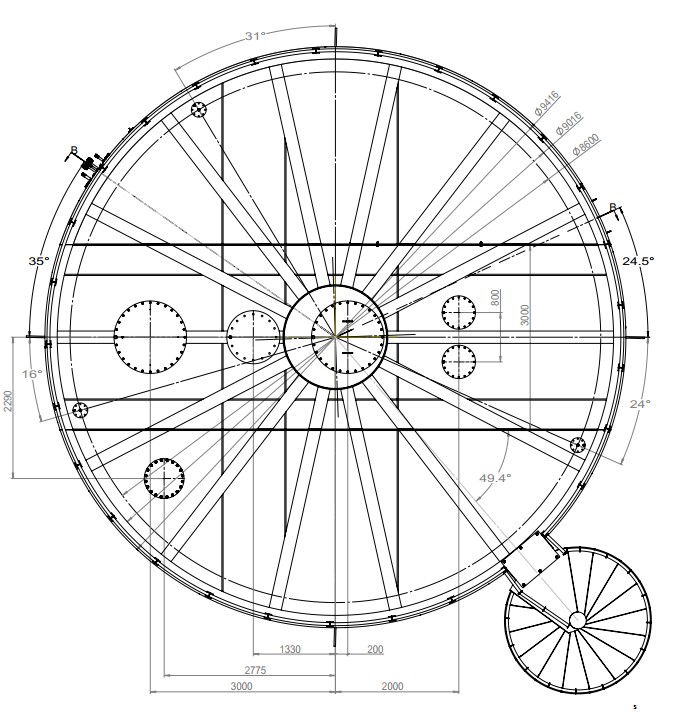}
    \caption{Mechanical structures of the OSIRIS WT.}
    \label{fig:WT-mechanics}
\end{figure*}

There are two modes of access to the tank. A nearly rectangular side door
close to the hall floor (about 150\,cm in height and 70\,cm in width) and a
circular man hole of 100\,cm inner diameter on the top. Both are realized as
flanges. All feed-throughs for pipes and cables into the tank are realized
by the use of several large-diameter blind flanges (50--70\,cm). The covers
were equipped either with individual plastic squeeze feed-throughs for cables
or welded on smaller flanges for piping. Piping for scintillator is guided in
through a central top flange that also holds the Head Tank and out through a
flange on the tank side near the floor. The ACU~\cite{ACU-LIU201419} is
mounted to a slightly off-center flange on the tank top, PMT cables are fed
through two further top flanges. A further auxiliary flange has been used
only during installation to mount a Filter Fan Unit (FFU).

The tank was erected in the back section of the Scintillator Hall of the
underground laboratory of JUNO. Its mechanical dimensions---as those of the
overall experimental setup---had to be adjusted to fit into the allocated
footprint and hall dimensions. When the concrete floor of the hall was cast,
two quadratic stainless steel plates of 7\,cm thickness each were integrated
into the floor to provide additional shielding from gamma radiation emitted
from the rock underneath the detector. In addition, a layer of rectangular
acrylic sheets (1\,m $\times$ 2\,m) with 2\,cm thickness was installed to
decouple the tank thermally from the hall floor and rock. This reduced the
cooling power necessary to keep the water inside the tank at a level of
21--24$^{\circ}$C while the rock floor is at a temperature of $\sim$30$^{\circ}$C.

Inside the WT, a 3\,mm-strong black HDPE liner (provider: GSE
International\footnote{GSE International, Xingguo Rd., Ande Street,
Lingcheng District, Dezhou 253500, Shandong, China}) covers all surfaces.
Individual pieces 3\,m in width are connected by heat-welding to form a
water-tight enclosure. This serves several purposes: foremost, the
water-tightness of the tank, but also the prevention of direct contact of
ultrapure water and carbon steel to prevent rust and a radon barrier reducing
radioactive background level inside the Water Tank. While the liner is
flexible, the inside of all flanges are covered with a precast layer of stiff
HDPE. All foot-points of the Stainless Steel Frame are featuring a double
layer of HDPE, once below, once above the mounting points and equipped with
O-rings. The corresponding screws have been covered with epoxy to increase
water tightness. The HDPE liner is completely covering the sides and the
floor area of the tank, as well as most of the bottom side of the top lid.

The filling level of the shielding water is about 2--5\,cm below the top lid,
thus providing stable hydrostatic pressure. The maximum filling height is
defined by the upper open end of the vertically mounted draining pipe
(Sect.~\ref{sec:LHS/GHS}). This level is regulated by the relative inflow to
and outflow of water from the WT\footnote{It should be noted that the WT is
not entirely water-tight, losing 250--400 liters of water per hour. This is
due to some small local imperfections in the welding lines of the HDPE
liner. The loss is balanced by an increased inflow.}. The small volume above
the water surface is buffered with a steady flow of pure nitrogen, reducing
the potential influx of radon from the ambient air.
\FloatBarrier
\section{The PMT system, electronics and trigger}

OSIRIS is instrumented with 76 large-area 20-inch photomultiplier tubes (PMTs)
and adopts the JUNO readout architecture to ensure full compatibility with the
JUNO data acquisition, trigger, and timing systems. The PMT array is divided
into two subsystems: 64 PMTs face inward toward the AV to detect scintillation
light from events in the liquid scintillator, while the remaining 12 PMTs are
located outside the optical separation and serve as a Cherenkov veto for
cosmic muons. The geometric optical coverage of the inner array is
approximately 9\%. Together with an average photo detection efficiency of
25\%, the corresponding naive expectation for the photo electron yield is
225\,p.e./MeV. The readout system consists of underwater front-end electronics
connected to dry back-end electronics via synchronous and asynchronous
Ethernet-based links. Physics triggers are formed based on PMT hit
multiplicity within a fixed coincidence window.

\subsection{Photomultiplier tubes (PMTs)}

The original OSIRIS design \cite{Abusleme:2021epjc} foresaw the use of
20-inch dynode PMTs manufactured by Hamamatsu Photonics
\cite{Embedded-BELLATO2021164600}. During detector construction, a
systematic failure of the high-voltage (HV) units integrated in the PMT
bases was identified. Due to time constraints before commissioning, a
repair campaign was not feasible. The PMT system was therefore replaced
with 76 20-inch micro-channel plate PMTs (MCP-PMTs) produced by NNVT,
identical to those deployed in the JUNO central detector
\cite{rodphai2024designintegrationjunoosiris}. These PMTs feature similar
or better photo detection efficiency but on the
other hand a much broader transit-time-spread (FWHM of $\sim$20\,ns),
limiting the capabilities for time-based vertex reconstruction and pulse
shape discrimination. On the other hand, this switch in the PMT and
readout scheme also meant that the operation of OSIRIS one year prior to
the JUNO main detector offered the immediate possibility to operate and
debug this small-scale version of the JUNO photo-detection system under
realistic conditions.

\begin{figure}
    \centering
    \includegraphics[width=\linewidth]{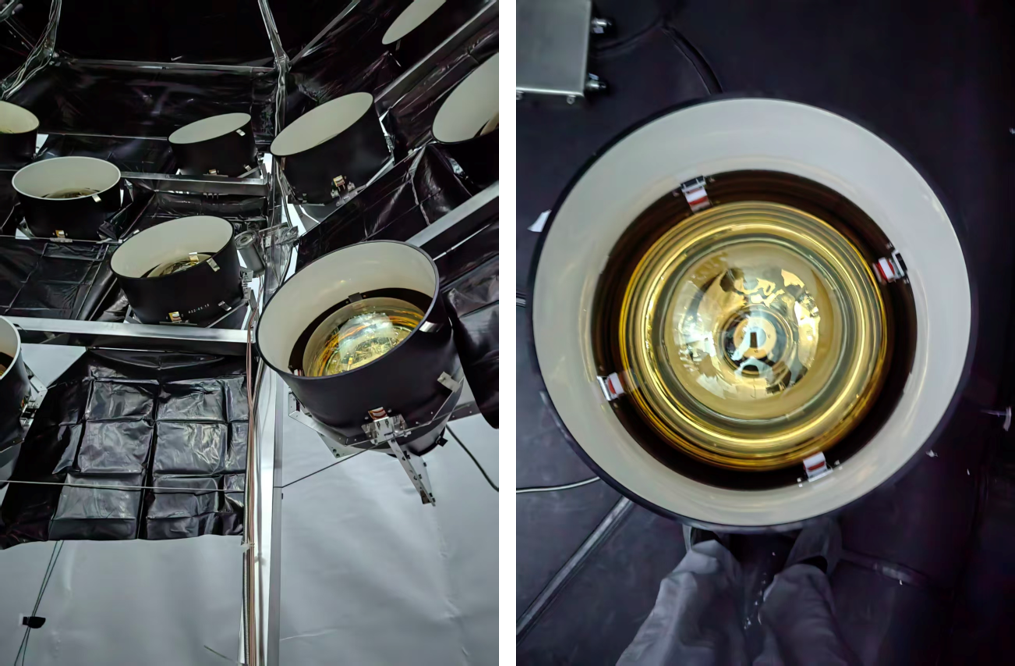}
    \caption{OSIRIS used MCP-PMT with front light concentrator and EMF
        shielding during installation.}
    \label{fig:pmt}
\end{figure}

Unlike the JUNO central detector, which employs an active compensation
system for the Earth's magnetic field (EMF), OSIRIS relies on individual
magnetic shielding of each PMT~\cite{Abusleme:2021epjc}, as visible in
Fig.~\ref{fig:pmt}. Within OSIRIS, all PMTs are operated at a nominal gain
of $1 \times 10^7$. Upon initial installation, the inner array featured
an average dark rate of $\sim$20\,kHz; after filling the detector with
water, this decreased to $\sim$10\,kHz due to shielding from external
backgrounds. The outer veto PMTs exhibit rates in the range
25--40\,kHz, reflecting their reduced shielding and the selection of
low-noise PMTs preferentially for the inner array.

\subsection{Electronics}

\begin{figure*}[!ht]
    \centering
    \includegraphics[width=0.9\linewidth]{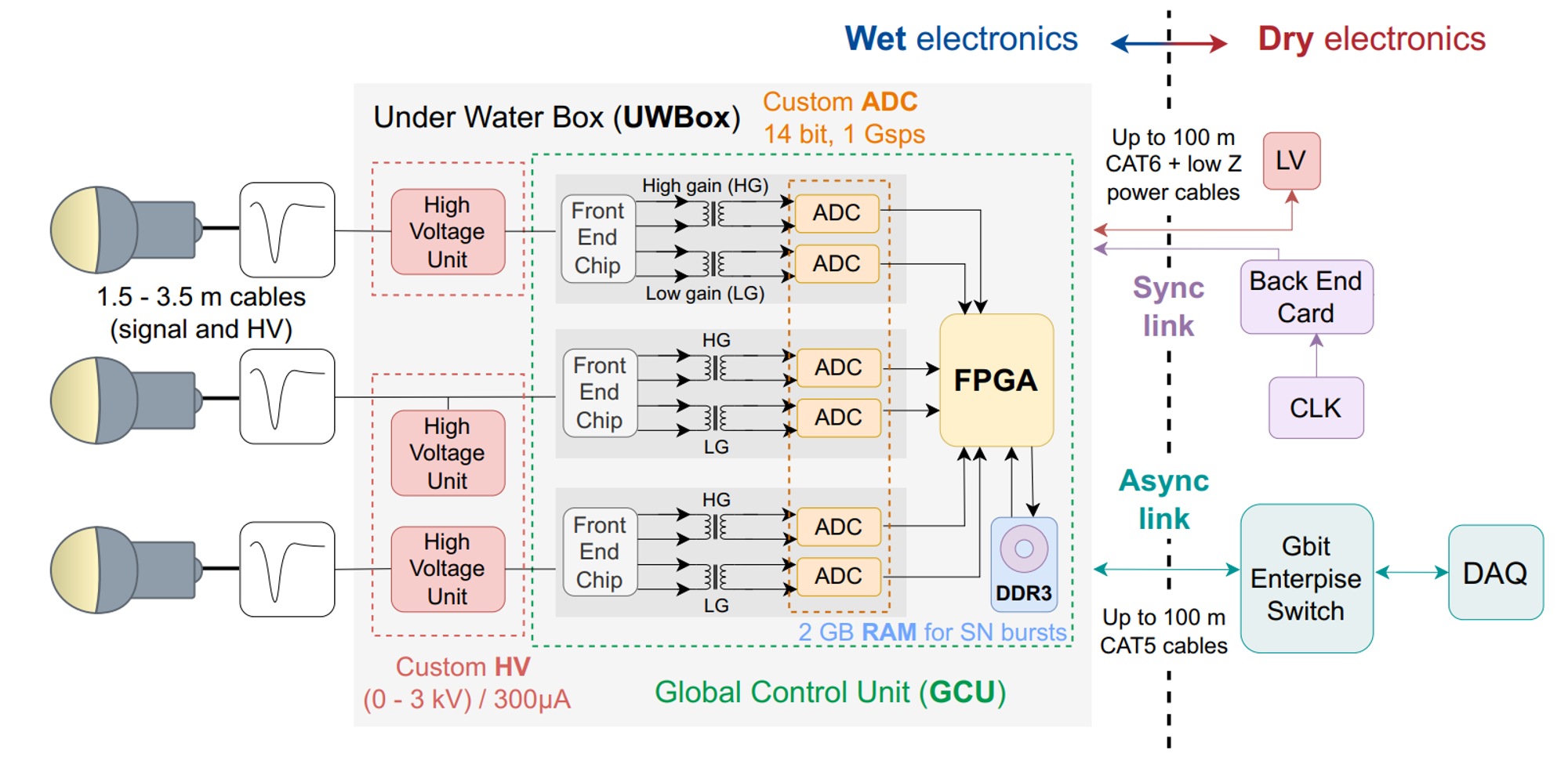}
    \caption{Schematic of the OSIRIS PMT readout electronics, following
        the JUNO readout architecture.
        The system is divided into underwater (wet) electronics housed in
        the UWBox and dry back-end electronics outside the Water Tank,
        connected via Ethernet and power cables.}
    \label{fig:1F3:schema}
\end{figure*}

Same as JUNO \cite{JUNO-elec-mass-COPPI2023168255}, OSIRIS electronics
system can be separated into two main parts (Fig.~\ref{fig:1F3:schema}):
the underwater electronics and the dry electronics. Three PMTs are connected to one underwater box (UWBox) via a 50\,$\Omega$ coaxial cable in a bellow with lengths of 1.5\,m or 3.5\,m.
Inside the UWBox, the
analog signals are forwarded to a Global Control Unit (GCU) for
digitization. The PMT signal is processed in two streams. A high-gain
(1:1) channel for low hit occupancies in the range of 0--128~p.e. as
experienced in the case of regular scintillation events, and an
additional low gain (7:1) channel providing a range of 0--4000~p.e.
suitable for the detection of the very bright signals induced by cosmic
muons crossing the scintillator volume. For each channel, a 14-bit 1-Gsample/s custom designed ASIC converts the analog input to digital signals. In addition, each UWBox
contains three programmable High Voltage Units which provide the bias
voltage to the LPMT voltage divider.

In total, 26 UWBoxes distributed throughout the Water Tank volume
provide power and readout capabilities to the 76 PMTs, i.e.\ 64 PMTs of
the inner array, 12 PMTs in the muon veto. Each GCU is in turn connected
to the central dry electronics (back-end card) outside the Water Tank.
Three cables run within a water-tight stainless-steel bellows directly
welded to the UWBox housing: two Ethernet cables (CAT-5 and CAT-6)
providing an asynchronous link for data transmission and a synchronous
link for time synchronization of the GCUs, and a single low-resistance
power cable. The length of these cables ranges between 30\,m and
100\,m. Time synchronization is achieved by an {\it in-situ} measurement
of the signal run-time along the cables. The relative time
synchronization between channels achieved is well below 10\,ns.

This relative synchronization can be further improved based on the laser
calibration system described in Sect.~\ref{sec:Calib}. For this purpose, a
27-th GCU has been installed on top of the Water Tank to record the
reference signal driving the picosecond laser, providing a common start
signal.

More detailed descriptions of PMTs and front-end electronics are provided
in Refs.~\cite{JUNO-elec-meeting-Petitjean_2022,JUNO-elec-mass-COPPI2023168255,JelminiBeatrice2021CotJ}.

\subsection{Trigger and data acquisition}

The central element of the OSIRIS trigger and clock distribution system
is formed by a single JUNO Back-End Card (BEC)
\cite{JUNO-elec-mass-COPPI2023168255,JUNO-elec-meeting-Petitjean_2022}.
All 27 GCUs are connected to a single BEC via CAT6 cables. The BEC acts
as a concentrator for trigger request signals from GCUs, performing
latency compensation.

Trigger requests are processed by a Trigger/Timing Interface Mezzanine
(TTIM). Upon validation, the corresponding waveforms are transmitted to
the data acquisition (DAQ) event builder via the A-link. Data transfer
uses the TCP/IP protocol, while IPbus \cite{JUNO-elec-mass-COPPI2023168255}
is employed for slow control, monitoring, and configuration.

Physics triggers are formed based on the multiplicity of PMT hits within
a 64\,ns coincidence window across the 76-PMT array. The waveform
readout window is 608\,ns with a pre-trigger of about 200\,ns, sufficient
to record almost the entire scintillation profile and optimize photon
collection for energy measurement. A minimum dead time of 600\,ns is
imposed before a subsequent trigger can fire. The resulting efficiency
for tagging $^{212}$Bi--$^{212}$Po coincidences ($\tau = 431$\,ns) via
both single- and double-trigger topologies is discussed in a forthcoming
publication on OSIRIS analysis~\cite{osiris:analysis}.

For standard operation, a threshold of 20 coincident PMT hits is applied,
based on the number of PMTs registering a signal above threshold within
the coincidence window, irrespective of the collected charge. The
corresponding energy threshold is approximately 0.2~MeV. Dedicated
low-threshold runs were performed with a requirement of 8 coincident PMT
hits (approximately 0.1~MeV) to enhance sensitivity to low-energy events,
in particular for the measurement of the $^{14}$C decay rate.

Within the standard 608\,ns window, the chance to detect an accidental
dark noise hit is $\sim$0.6\%, or $\sim$5\% for the total PMT array.
Consequently, the rate of accidental dark-noise is negligible in both
configurations (considering the even shorter trigger window) and has
negligible influence on the detector's energy resolution.

For calibration runs using light calibration system(s), i.e.\ optical
fiber and LED systems, an external reference signal provides an
independent trigger, allowing waveform acquisition without imposing the
standard multiplicity condition. An additional trigger-less readout mode is also supported for system test without FEC or pure T/Q mode (only readout of the processed hit time and charge), in which locally triggered waveforms from all channels are directly transmitted to the DAQ without centralized trigger validation. In this configuration, all digitized waveforms, including
those originating from dark noise, as well as the laser reference signal
are recorded. 
\section{The DAQ and online monitoring}

\subsection{Data Acquisition: EventBuilder}

The OSIRIS Event Builder (EB) is the data acquisition software responsible for
collecting PMT waveform data from the detector front-end electronics,
reconstructing events based on time coincidence, sending the events to the
online analysis server for real-time monitoring and writing the results to
disk for offline analysis. The design of the software is based on the
following requirements.

\begin{itemize}
  \item \textbf{Data rate}: Although the physics event rate in
    standard/normal running of OSIRIS is relatively modest at around
    10\,Hz, when operating in calibration mode, it operates at around
    2.5\,kHz per channel. The system must be able to process this
    continuous data stream without introducing dead time or losing hits.
    This upper rate limit is set by the hardware, such as the bandwidth
    of the network switches and not the software itself.
  \item \textbf{Timing precision}: The identification of BiPo
    coincidences---in particular the fast $^{212}$Bi--$^{212}$Po decay
    ($\tau = 431$\,ns) and the $^{214}$Bi--$^{214}$Po decay
    ($\tau = 237\,\mu\mathrm{s}$)---relies on the Event Builder's ability
    to sort and process incoming hits into events with precise time
    ordering across all 76~PMTs and 27~asynchronous GCU readout channels.
  \item \textbf{Stability}: OSIRIS must operate reliably for extended
    periods with minimum downtime; the DAQ therefore includes fault
    tolerance and the ability to recover gracefully from transient errors
    without introducing significant down time.
  \item \textbf{Integration}: The OSIRIS DAQ operates within an
    infrastructure that includes slow control systems, run control,
    environmental monitoring and data quality tools, and is designed to
    integrate seamlessly into this infrastructure.
\end{itemize}

\begin{figure}[!th]
    \centering
    \includegraphics[
        height=0.5\textheight,
        keepaspectratio
    ]{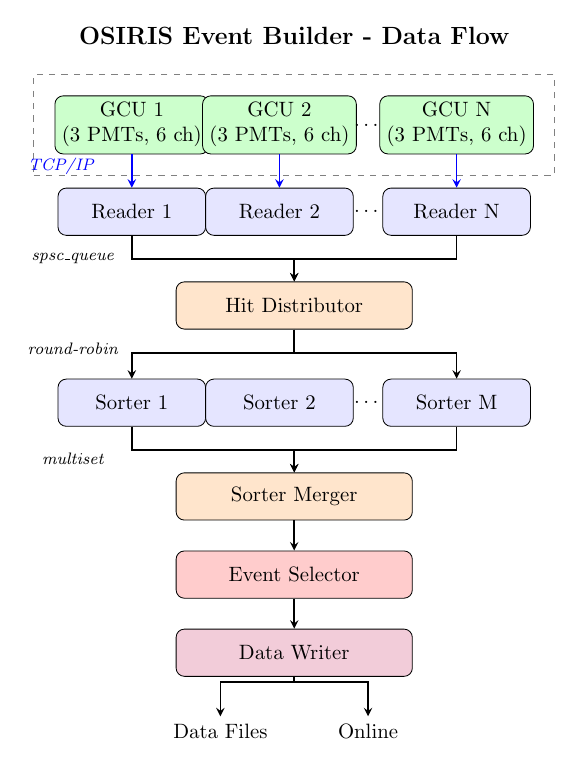}
    \caption{Data flow of the OSIRIS Event Builder (EB).}
    \label{fig:eb_dataflow}
\end{figure}

Whenever a channel exceeds threshold, the front-end electronics transmit a
fixed-format binary data pack\-et to the Event Builder. Each packet represents
a single PMT hit. It contains a header with a 48-bit timestamp (8\,ns
resolution) and a channel identifier, followed by the digitized waveform
samples and a trailer. The Event Builder receives these packets from all
27~GCUs over TCP/IP and processes them through the multi-threaded pipeline
shown in Fig.~\ref{fig:eb_dataflow}.

Dedicated \textit{reader threads}---one per GCU---maintain persistent TCP
connections to the front-end electronics. They receive the continuous byte
stream, parse the incoming packets, and produce hit data structures that are
passed to the next stage via lock-free queues. The \textit{hit distributor}
collects hits from all reader threads and synchronizes the asynchronous GCU
streams. It buffers incoming data, identifies the globally oldest hit across
all input queues, and forwards hits to the downstream sorter threads in
round-robin order. Multiple parallel \textit{sorter threads} time-order the
hits using balanced binary search trees. Each sorter inserts incoming hits and
outputs the oldest entries once the time span in the tree exceeds a
configurable sort window. This step absorbs any residual timing jitter
introduced by the network transport. The \textit{sorter merger} then performs
an $N$-way merge on the outputs of all sorters, producing a single globally
time-ordered hit stream for the entire detector.

The \textit{event selector} applies a sliding-window coincidence trigger to
this ordered stream. When the number of PMT hits within a configurable time
window exceeds a multiplicity threshold, all hits in a surrounding
pre-trigger and post-trigger window are grouped into a physics event.
External calibration triggers (\textit{e.g.}\ LED pulser signals) are
identified by a dedicated GCU port and handled alongside physics triggers.
Finally, the \textit{data writer} writes the constructed events to disk in a
compact binary format. It can optionally stream events in real time to the
online monitoring framework (Sect.~\ref{sec:online}) via TCP.

The software is structured into modular, well-defined functional components
with clear interfaces, as shown in Fig.~\ref{fig:eb_dataflow}, so that
individual modules can be modified or extended independently. All
significant system events are time-stamped, and key performance metrics are
continuously reported via the EPICS control system for operational
monitoring. As seen in Fig.~\ref{fig:eb_dataflow} hit data packets from
27~GCU reader threads are passed via lock-free queues to the hit distributor,
which synchronizes the asynchronous input streams and forwards hits in
round-robin order to parallel sorter threads. Each sorter time-orders hits
using a balanced binary search tree, absorbing residual timing jitter from
the network transport. The sorter merger performs an $N$-way merge to
produce a single globally time-ordered hit stream, on which the event
selector applies a sliding-window coincidence trigger. Constructed events
are written to disk by the data writer and optionally streamed in real time
to the online monitoring framework.

\subsection{Online analysis and monitoring: Rootsorter}
\label{sec:online}

The online analysis framework used in OSIRIS is Rootsorter, which was
initially developed for COSY storage ring experiments in Forschungszentrum
Jülich \cite{daq_rootsorter} and subsequently heavily modified for OSIRIS
online analysis requirements. Rootsorter connects to the DAQ system over the
network during data taking to provide real-time monitoring of both detector
performance and physics signals, producing graphical output primarily in the
form of histograms and ROOT-based canvases displayed through a graphical user
interface. The framework is modular, allowing analysis modules to be added,
removed, or enabled on a per-run basis, and supports chained processing where
the output of one module can be used as input to subsequent modules. The
primary goal of the online analysis is to monitor the liquid scintillator
radiopurity in real time by reconstructing $^{214}$Bi--$^{214}$Po and
$^{212}$Bi--$^{212}$Po delayed coincidences from the $^{238}$U and
$^{232}$Th decay chains, respectively, providing continuously updated BiPo
rates within minutes of data acquisition. Alongside this physics objective,
Rootsorter serves as the data-quality monitor during standard data-taking
runs: shifters observe continuously updated histograms of trigger rates, PMT
charge and timing distributions, charge spectra, baseline stability, and
per-channel occupancy to verify that the detector is functioning normally.
In addition to online operation, Rootsorter can be run in offline mode on
recorded data, enabling analysis of high trigger-rate runs such as
calibrations or computationally intensive processing that is impractical
during live data taking. Rootsorter also writes fully reconstructed event
data to ROOT output trees, which serve as the input for all subsequent
offline physics analyses including radiopurity assessments and detector
characterisation studies. 
\section{Calibration Systems}
\label{sec:Calib}

In this section, a short description of the hardware of the calibration systems of OSIRIS is given. In an upcoming publication, an extensive description of the system, software, operation and results will be available.

The calibration systems of OSIRIS aim to calibrate the detector performance for timing, charge resolution, energy scale and vertex reconstruction. For this purpose, two independent calibration systems are used: a picosecond pulsed laser for timing and charge resolution of individual PMT channels, as well as a multi-gamma source for the calibration of energy scale and vertex reconstruction.

\subsection{Source calibration system}
\label{subsec:ACU}
The Automated Calibration Unit (ACU) is the source calibration system of OSIRIS. It is based on hard- and software inherited from the Daya Bay experiment~\cite{ACU-LIU201419}. It features three grooved wheels, which can be equipped with a calibration source each. These three wheels are installed on a turntable that can be used to move one of the deployment wheels to the calibration insertion point. A picture of the ACU can be found in Fig.~\ref{fig:calib_hardware}.

A variety of changes has been done to adapt the device for the use in OSIRIS. This includes on the one hand the installed sources, which have been changed to a low activity potassium source, a multi-gamma source consisting of $^{60}$Co, $^{65}$Zn and $^{137}$Cs as well as a triggered LED source capable of producing very short light pulses ($\approx 3$\,ns). Furthermore several changes in the connecting flanges have been done to assure compatibility to the liquid and gas handling system of OSIRIS. On the other hand, the control software of the system has been changed to include several stand-alone safety features as well as the connection to the slow control archiving system.

The potassium source of the ACU was used for in-situ low-activity checks of the system, whilst the multi-gamma source was used for vertex calibration. Since the LED source of the ACU is a redundancy to the laser calibrations system (see Sect.~\ref{subsec:LCS}) it was not used on a regular basis but in special calibration runs, only.

\subsection{Laser calibration system}
\label{subsec:LCS}
In addition to the ACU which is shortly described in Sect.~\ref{subsec:ACU}, OSIRIS features a Laser Calibration System which is responsible for the charge calibration of the system. The system consists of three main components: a pulsed, pico-second laser (pulse width $\approx 80$\,ps), the Light Distribution System (forwarding the light pulses to the diffusers) and the 24 diffusers which are distributed in the detector (eight above and below the acrylic vessel, eight on the PMT frame and eight in the veto volume).
\begin{figure*}[!t]
    \centering
    \begin{minipage}[b]{0.48\linewidth}
        \centering
        \includegraphics[width=\linewidth]{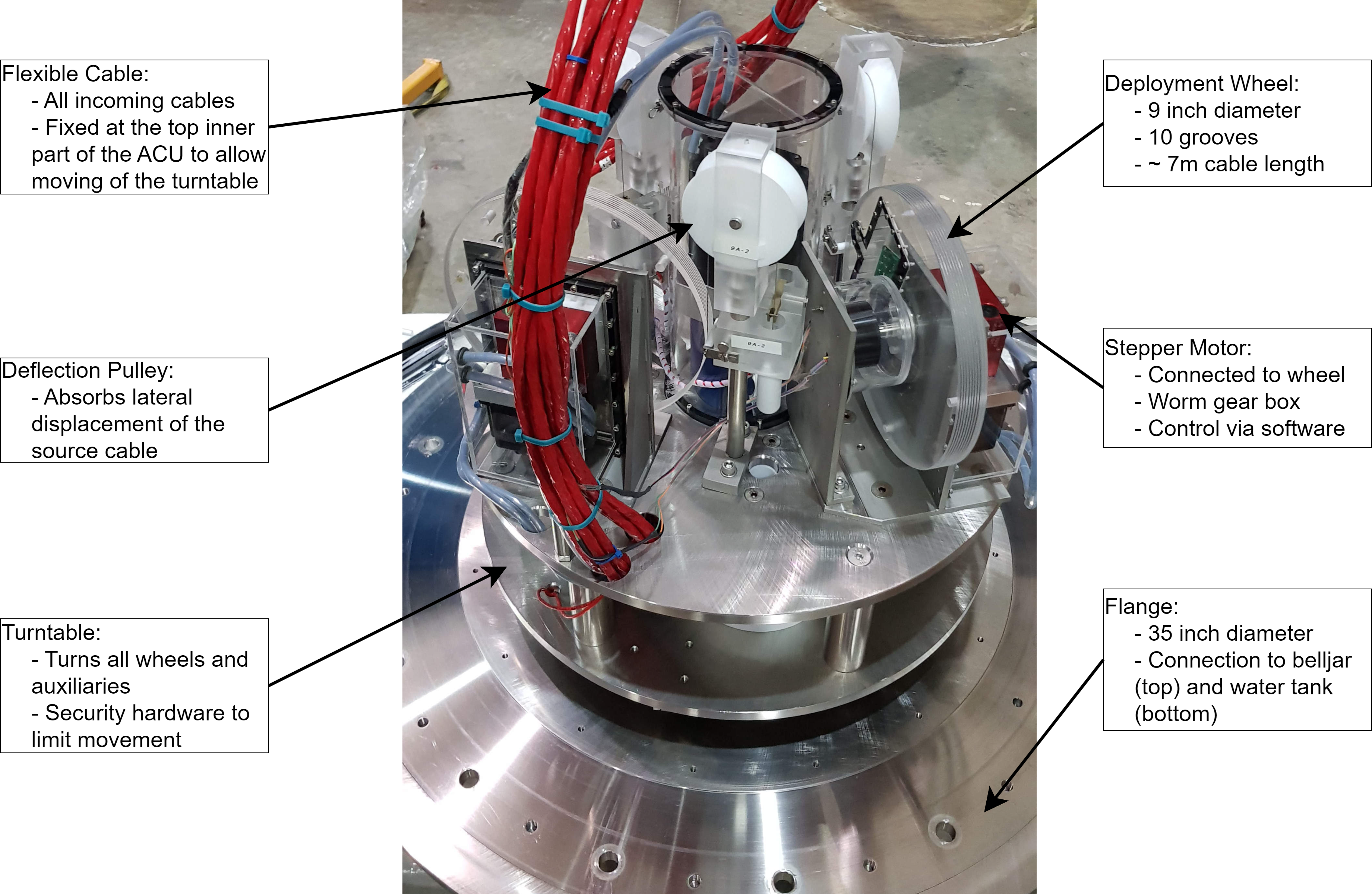}\\
        {\footnotesize (a)}
    \end{minipage}\hfill
    \begin{minipage}[b]{0.48\linewidth}
        \centering
        \includegraphics[width=\linewidth]{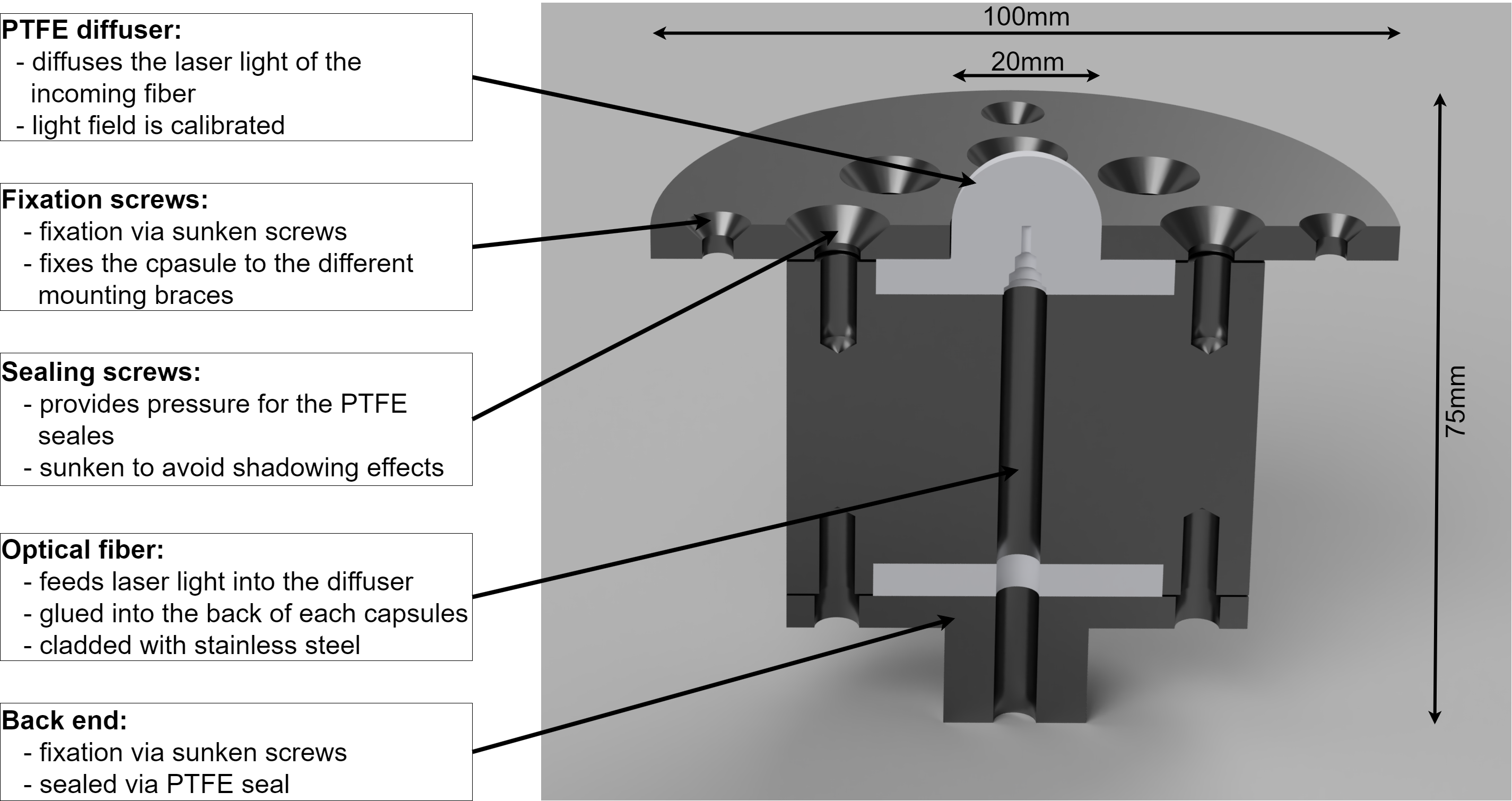}\\
        {\footnotesize (b)}
    \end{minipage}

    \vspace{1.5ex}
    \begin{minipage}[b]{0.9\linewidth}
        \centering
        \includegraphics[width=\linewidth]{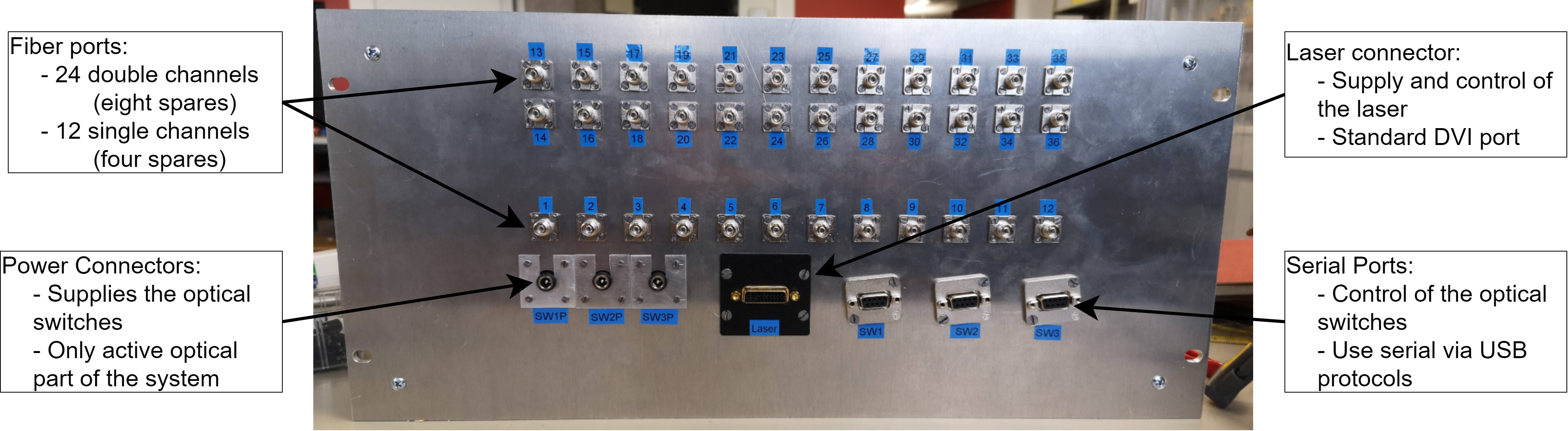}\\
        {\footnotesize (c)}
    \end{minipage}

    \caption{Overview of the calibration hardware of OSIRIS.
             (a)~Schematic of the Automated Calibration Unit (ACU), with
             the hardware highlights labeled.
             (b)~~CAD rendering of the diffuser capsule; the center PTFE bulb
             diffuses the laser light guided in by the optical fiber and thus allows an identical photon emission over a broad angular range. Each diffuser is installed into a mounting brace, which is then connected to the PMT frame.
             (c)~Front view of the light distribution system of the laser
             calibration system, with the I/O ports labeled.}
    \label{fig:calib_hardware}
\end{figure*}

The diffuser above and below the vessels can be used individually, whilst the diffusers in the veto and on the PMT frame can be used in pairs (one of each system). In that way, it is on the one hand possible to illuminate each PMT on a similar level. On the other hand, leaking of calibration light between the two volumes (inner and veto) can be neglected in that way. Furthermore, a simultaneous calibration of inner and outer detector can be done.

The control software of the system has been realized in LabVIEW and included via EPICS into the slow control archiving system of OSIRIS. OSIRIS was calibrated at least every two months using this system, a subsequent analysis provided calibration constants to be used by the general OSIRIS data analysis.

In Fig.~\ref{fig:calib_hardware} a picture of the light distribution system and the diffuser capsule can be found.

\FloatBarrier
\section{Liquid and Gas Handling Systems}

\label{sec:LHS/GHS}
The liquid-handling system and gas-handling system provide the infrastructure required to fill, operate, and stabilize liquid levels inside the OSIRIS detector. They ensure controlled transfer of liquids, thermal and mechanical stability, and an inert environment for all scin\-tillator-containing volumes.

\subsection{Scintillator System}
The scintillator system transfers LS from the JUNO main line into the OSIRIS acrylic vessel and allows for the functionality described in Sect.~\ref{sec:detector_design}, i.e.\ control of filling, self-circulation, continuous exchange and draining of LS. Here, we describe the main components of the system.

To decouple OSIRIS operations from variations in the JUNO supply, the LS first enters a 6\,m\textsuperscript{3} stainless-steel {\bf buffer tank} with a nitrogen buffer (manufactured by FINE).

\begin{figure*}
    \centering
    \includegraphics[width=0.99\linewidth]{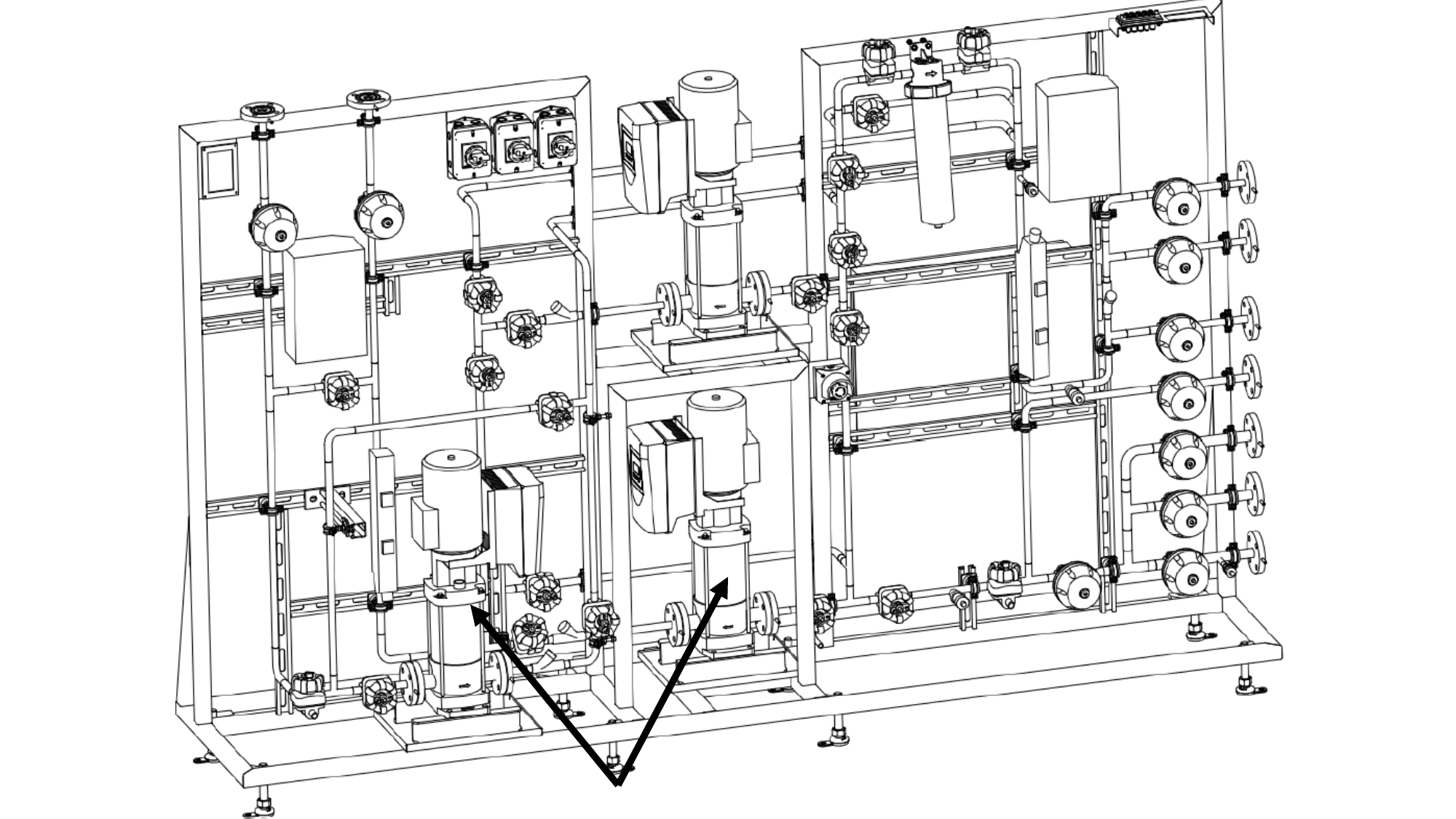}
    \caption{The OSIRIS LS pumping station features two Nanfang pumps for filling and draining the detector respectively.}
    \label{fig:ls_pumping_station}
\end{figure*}

From there, the LS is supplied to the {\bf LS pumping station}, manufactured by F\"ath~\cite{faeth}, which houses two Nanfang pumps~\cite{nanfang}: one feeds LS through the head tank into the AV, while the second extracts LS from the AV and returns it to the JUNO main line. A dedicated return line from the AV bottom enables both closed-loop circulation within OSIRIS and transfer back to the facility line, depending on the operational mode. A schematic picture of the LS pumpin station can be found in Fig.~\ref{fig:ls_pumping_station}.

Each pump outlet includes a 50\,nm PALL particle filter~\cite{pall} to ensure LS cleanliness; both filters can be bypassed if required during commissioning or diagnostics. Flow meters downstream of each pump track the pumped volume, while pressure and temperature are monitored at the station inlet and downstream of the second filter to capture both suction and discharge conditions. Manual and pneumatic valves from GEM\"U~\cite{gemue} are equipped with PTFE diaphragms.

The {\bf Head Tank} is an 85\,L vessel in the upper cleanroom. Connected to the AV via a 3'' pipe, it buffers slow thermal volume changes and stabilizes the hydrostatic head seen by the AV. The larger head tank cross-section (compared to the AV chimney) reduces apparent level excursions during temperature transients and makes fine level control during filling easier. Nitrogen blanketing is maintained at the headspace to avoid air exposure (see Sect.~\ref{sec:LHS/GHS}).

The line leading toward the Head Tank is equipped with two 4\,kW {\bf heating bands} capable of warming the LS by up to 4\,\textdegree{}C, sufficient to maintain the $\geq$ 2\,\textdegree{}C temperature gradient required for stable stratification in the AV. This pre-heating mitigates mixing when adding fresh LS during operations. A similar effect is induced by the inlet pump.

The system is controlled by a Siemens S7-1500 {\bf PLC unit} that provides control of the valves, readout of essential sensors and interlocks. A local interface allows manual operation. During the initial filling of the detector, the pneumatic valves were operated manually from a remote PC while observing the readouts of the flowmeter and hydrostatic pressure sensors inside the detector to ensure a safe process. 

All components in contact with the LS within the pumping station and lines have been selected for {\bf chemical compatibility}. Pipes, pumps and valve bodies are from 316L stainless steel (electropolished with a surface roughness of less than Ra$_{\mathrm{avg}}$ $\leq$ 0.60\,\textmu{}m). Seals are LS-compatible (e.g.\ PTFE), as are the pump internal wear parts (e.g.\ tungsten-carbide seal faces). The station and line routing were designed to minimize dead volumes and allow full flushing with LS from the JUNO line to the designated dump ports during cleaning procedures.

To limit the ingress of radon and oxygen into the LS system, LS-line flanges employ {\bf double O-ring seals} with nitrogen flushing of the interspace, and sensitive valve clusters and flanged assemblies are enclosed in nitrogen-purged shrouds.

\subsection{Water System}
The water system maintains the steel tank in a permanently filled state, providing both radiological shielding and thermal stabilization for the LS. To achieve this, the water first enters a stainless-steel {\bf water pumping station} designed by F\"ath~\cite{faeth}, which is capable of supplying cooled water to the tank and returning water to the facility dump when required.

\begin{figure}[t]
    \centering
    \includegraphics[width=0.99\linewidth]{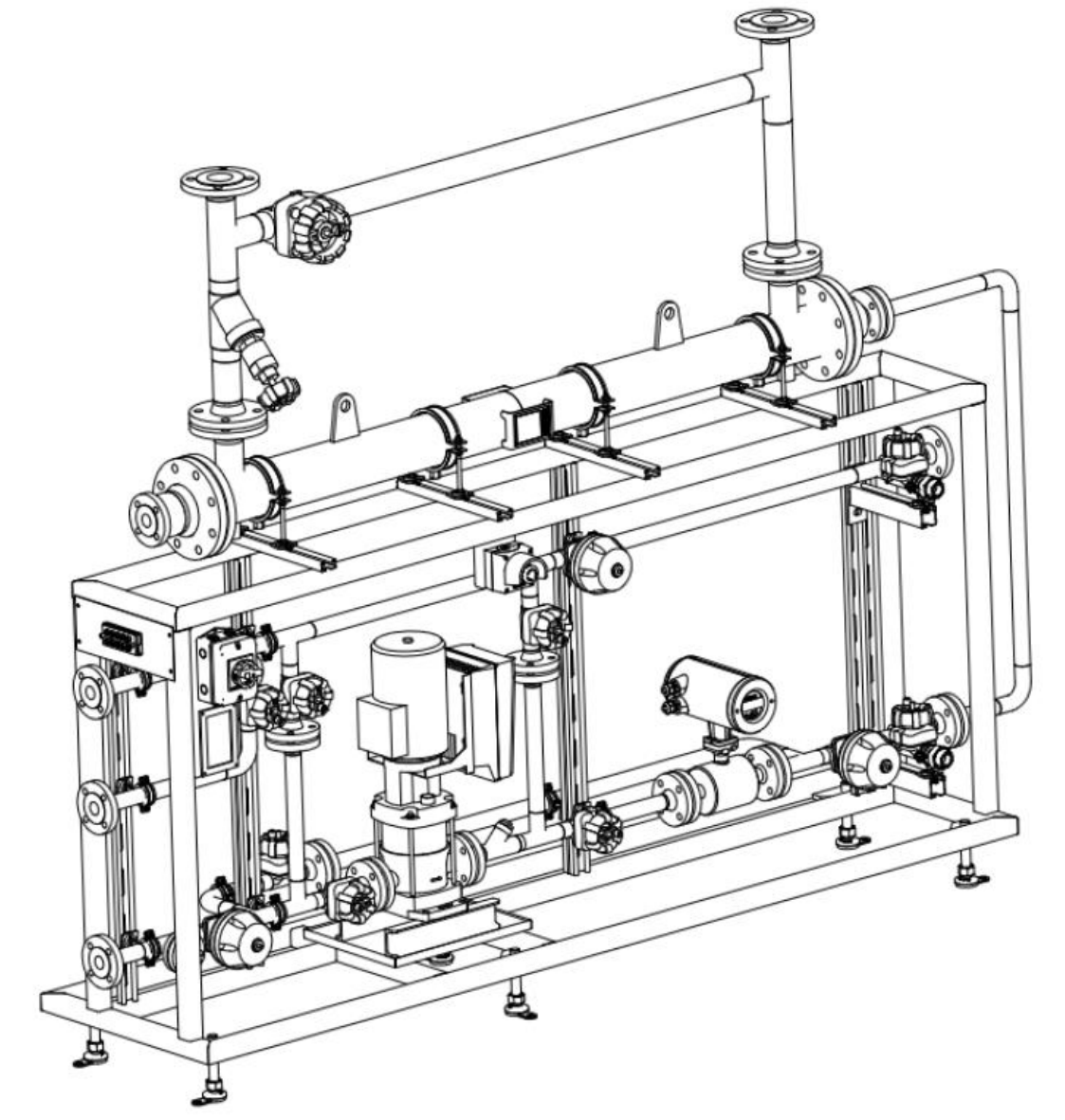}
    \caption{The OSIRIS water pumping station features a high pressure inline pump from KSB, a flowmeter and a chiller on top of the station to be able to cool the incoming water down.}
    \label{fig:water_pumping_station}
\end{figure}

The pumping station houses a KSB~\cite{ksb} high-pres\-sure inline pump and a chiller unit that cools the water prior to injection. A flow meter downstream of the pump monitors the injected volume, and valves from GEM\"U\\
~\cite{gemue}, identical to those used in the LS pumping station, ensure reliable flow control. All wetted components are chemically compatible with purified water, and the system layout minimizes stagnant volumes to allow efficient flushing during commissioning and maintenance. A schematic of the water pumping station can be found in Fig.~\ref{fig:water_pumping_station}.

Water is supplied to the steel tank through three dedicated inlet lines. A simple bottom inlet is used for initial filling and draining. A second inlet feeds a set of concentric PE cooling rings on the tank floor, which feature downward-facing holes spaced every 10\,cm to distribute cooled water uniformly and counteract heat ingress from the ground. A third inlet supplies a PFA ring mounted around the base of the acrylic vessel, with upward-facing holes that direct cooled water along the AV outer wall to support the formation of the required temperature gradient inside the LS.

The water-filled {\bf steel tank} provides passive shielding from external radiation and particles, and stabilizes the AV through buoyancy and hydrostatic pressure. A detailed description of the tank design is given in Sect.~\ref{sec:watertank}. A drainage port located 10\,cm below the tank roof returns overflow or extracted water back to the pumping station, from where it can be routed to the dump.

\subsection{Sensors}
Aside from the sensors inside the pumping stations, OSIRIS features a range of additional sensors inside the detector itself. Inside the steel tank, 44 temperature sensors measure the water temperature at different positions and heights to understand the temperature distribution. Two hydrostatic pressure sensors measure the water level in redundancy. Two gas pressure sensors measure the nitrogen blanket on top.
In the inner detector, one hydrostatic pressure sensor measures the total level of LS inside the AV and the head tank, while another hydrostatic pressure sensor, located on the bottom of the head tank itself, measures only the level inside the head tank. In addition, two gas pressure sensors are measuring the nitrogen blanket inside. 
One gas pressure sensor measures the blanket inside the buffer tank.
Those sensors are connected to a readout card NI-9208 \cite{9208} from National Instruments \cite{NI} and read out via a compactDAQ chassis cDAQ-9178 \cite{cDAQ} and a computer using LabVIEW.

\subsection{Gas Systems}
To prevent any contact of LS with air, OSIRIS employs a dedicated {\bf gas system} that maintains a continuous nitrogen blanket above all LS surfaces. The system, largely repurposed from the Double Chooz experiment and adapted to OSIRIS requirements, receives N$_2$ from the JUNO nitrogen plant and reduces it to low pressures of order of 10\,mbar before distributing it to all relevant subsystems, including the head tank, buffer tank, steel tank, ACU and the level measurement pipe. Downstream, the used nitrogen is collected and routed to the LS hall exhaust, ensuring a constant flow of high-purity N$_2$ wherever LS might otherwise encounter air.

\begin{figure}[t]
    \centering
    \includegraphics[width=0.99\linewidth]{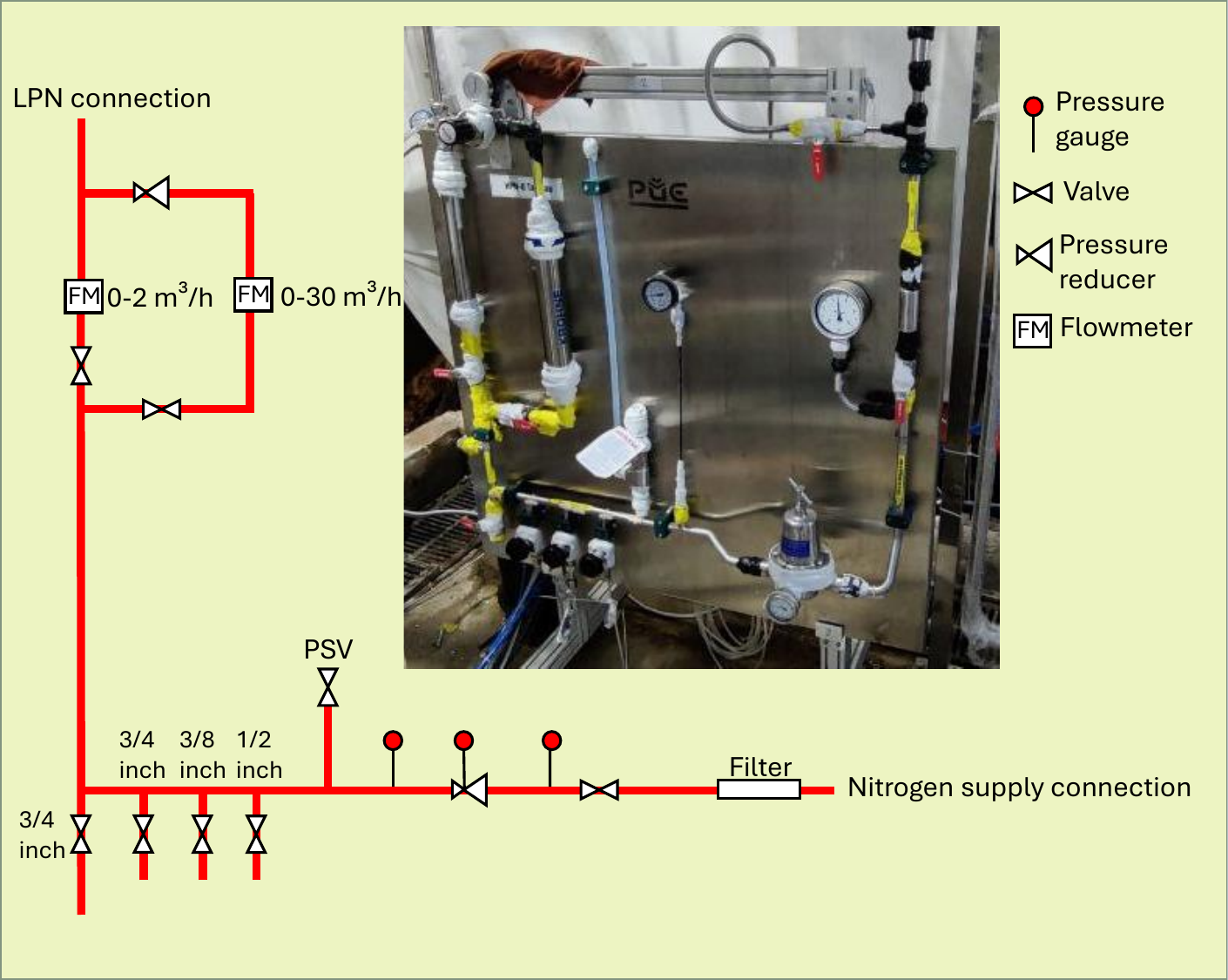}
    \caption{The OSIRIS HPN module features several pressure reducers as well as an overpressure safety valve. Further, it consists of two lines, one for flushing the whole detector and one for blanketing.}
    \label{fig:hpn_schematic}
\end{figure}

The high-pressure nitrogen enters OSIRIS through the {\bf high-pressure nitrogen module (HPN)}, where its pressure is first reduced to 2\,bar and led through an overpressure safety valve. Behind this valve, two flow paths are available: a high-flux line without additional pressure regulation, used for flushing the AV and steel tank before first filling; and a second line equipped with a lower-range flow meter and an additional pressure reducer, which delivers nitrogen to the top of OSIRIS for distribution to the various subsystems. Additional N$_2$ ports at the bottom of the module provide flushing capability for the LS pumping-station flanges. A picture of the HPN module can be found in Fig.~\ref{fig:hpn_schematic}.

\begin{figure}[t]
    \centering
    \includegraphics[width=0.99\linewidth]{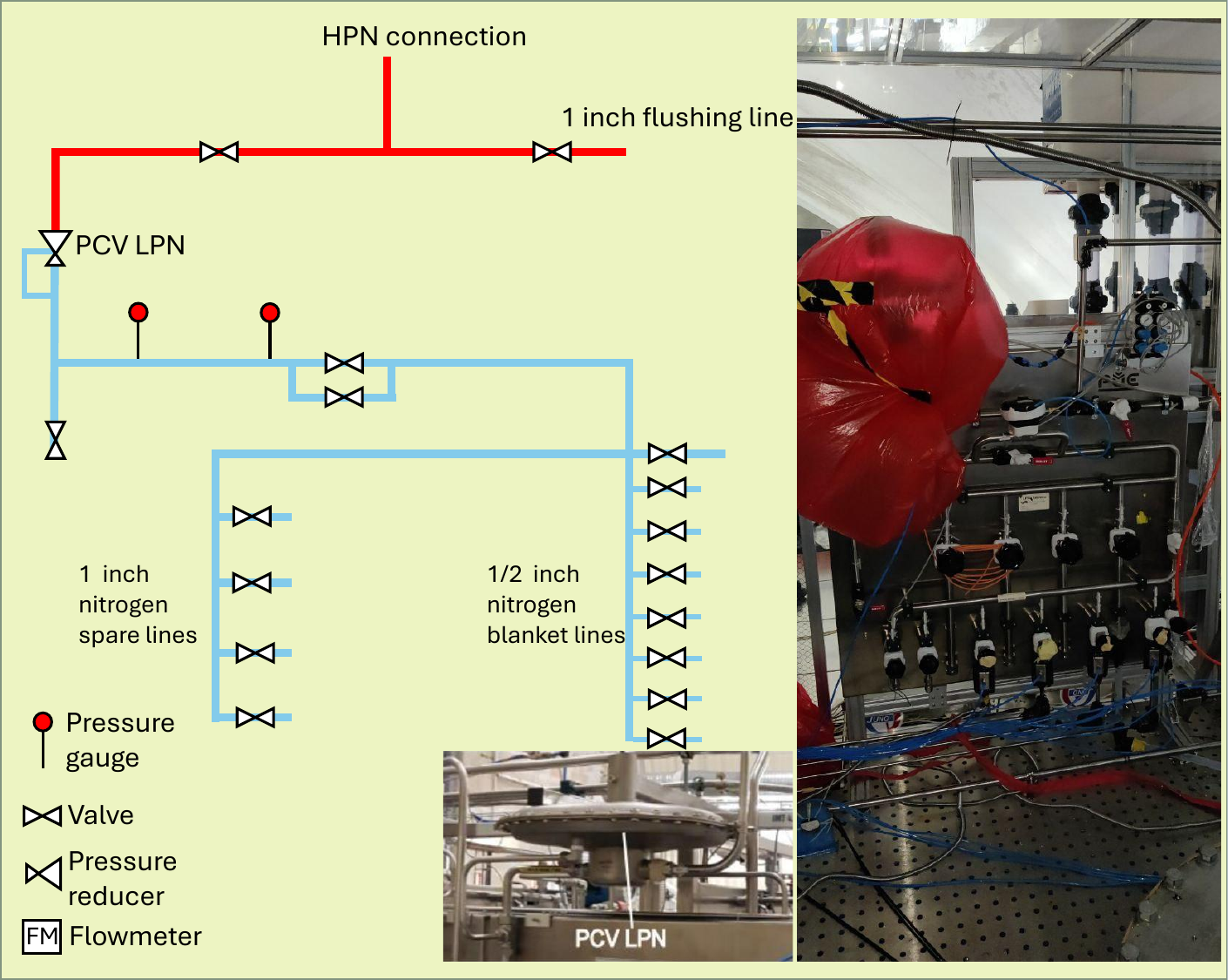}
    \caption{The OSIRIS LPN module features several exits to make sure all volumes of the detector can be blanketed with nitrogen.}
    \label{fig:lpn_schematic}
\end{figure}

\noindent At the top of OSIRIS, the {\bf low-pressure nitrogen module (LPN)} distributes nitrogen to components requiring continuous gas blanketing. During pre-filling flushing, nitrogen can be guided directly into the AV or steel tank. For normal operation, the gas passes through a Mankenberg pressure reducer that lowers the pressure to 10\,mbar before being routed to the head tank, level measurement line, buffer tank, ACU and steel tank. A picture of the LPN module can be found in Fig.~\ref{fig:lpn_schematic}.

All nitrogen exiting the subsystems is collected in the {\bf low-pressure ventilation module (LPV)} on top of OSIRIS. Here, the combined outflow passes through an active-charcoal filter before being discharged into the LS hall ventilation system, completing the low-pressure nitrogen line.

Due to initially higher-than-expected radon ingress, several improvements to the gas system and overall gas tightness were implemented. Nitrogen blanket pressures were increased, and critical locations in the LS filling and gas lines were examined and reinforced. All LS-line flanges and valves were enclosed in nitrogen-flushed plastic shrouds to provide an additional protective layer. For the stainless-steel gas lines, which employ Swagelok connectors, all connection points were enclosed in nitrogen-flushed steel boxes. The head tank was additionally placed inside a nitrogen-flushed tent to further limit radon intrusion. Finally, the LPV module was upgraded with three additional bubblers to suppress any potential backflow of nitrogen and enhance operational safety.

\section{Auxiliary Systems}
This section will discuss the several auxiliary and support systems of OSIRIS including the ambient situation and control of the detector as well as the operation outage precautions available to OSIRIS.

\subsection{\upshape Cleanrooms, Electronics, and Network Infrastructure}
\label{subsec:clean_rooms}
In addition to the main data taking and hardware control systems, OSIRIS features several auxiliary and support systems including clean rooms, climate controlled electronics cabinets, ventilation devices as well as a broad range of network infrastructure. A short description, the basic parameters as well as the operation of these systems will be given in the following:

\subsubsection{\upshape Clean rooms}
Two clean rooms have been set up for OSIRIS. These clean rooms are located on top of the tank housing critical parts of the liquid handling system (Head Tank, laser level measurement system) as well as on the ground next to the entrance manhole providing the opportunity for a clean installation of all in-tank parts and devices. Whilst the Top Clean Room (TCR) is a permanent building on the tank lid, the Ground Clean Room (GCR) has been only operated at the time of detector construction and commissioning.

Both clean rooms feature traditional filter fan units using HEPA filtration. Since the two rooms differ in their use case, there are also differences in their structure. Due to necessity of large parts being transported through the GCR, it features a large changing and cleaning room in front of the actual clean room area. In contrast to this, a conventional clean room lock (including blower unit, etc.) is installed on the TCR. Both clean rooms are equipped with sensors taking temperature and humidity data every five seconds. Additionally, a dehumidifier has been installed in the TCR to actively control the ambiance in the clean room. During the commissioning phase, both clean rooms have been tested to surpass the limits of clean room class 10\,000.

\subsubsection{\upshape Tank ventilation}
In addition to the clean room ventilation devices mentioned before, the tank itself has been equipped with an individual HEPA FFU by Weiss (type FU 6/9) to support work during installation. With a nominal airflow of 1\,200\,m\textsuperscript{3}/h, the unit is able to replace two air volumes of the WT per hour, with the exhaust air passing through the GCR. The combination of the tank FFU and the two external clean rooms permitted to reach clean room conditions of class 10\,000 during the installation phase. The tank FFU has been decommissioned after the installation phase of OSIRIS.

\subsubsection{\upshape Electronics cabinet}
Due to episodes of high humidity levels in the underground Scintillator Hall, the OSIRIS electronics have been operating in two isolated cabinets offering active control of humidity and temperature of the air inside. The larger of the two cabinets is housing all PCs, calibration systems controls and liquid handling system readouts of OSIRIS. All PMT related electronics, including BEC, power supplies and I/O electronics are placed in a second slightly smaller cabinet (LPMT cabinet). Additionally, three uninterruptible power supplies are used in the two cabinets (see Sect.~\ref{subsec:UPS} for details).

The electronics cabinet is equipped with an air conditioning device featuring 3.5\,kW of cooling power as well as dehumidifying capabilities. It is remotely controlled via MOD-bus and integrated into the slow control of OSIRIS. It is set to keep the temperature below 30\,\textdegree{}C as well as the humidity below 70\% relative humidity. In addition, a constant inflow of dry, oil-free compressed air is supplied via dedicated piping, lowering air humidity inside the cabinet.

The LPMT cabinet does not feature a distinct cooling unit since the housing features better air tightness and the heat load of the electronics is relatively low. Instead, the cabinet is supplied as well with compressed air via a dedicated pipeline.

\subsubsection{\upshape Network infrastructure}
During its normal operation, O\-SI\-RIS creates a significant amount of data which is transmitted to the data centers of JUNO. Hence, \\OSIRIS is equipped with a network capable of allowing high data transfers within and out of the subnet in addition to remote access to the on-site PCs and power-over-Ethernet capabilities to supply parts of the PMT electronics. Most of the necessary infrastructure including switches, interface cards and the NAS are included in the slow control system of OSIRIS, including remote maintenance capabilities. A short list can be found in Table~\ref{tab:network_infrastructure}.

\begin{table*}[t]
    \centering
    \caption{List of relevant network infrastructure devices. Not included are PMT-related DAQ devices as well as UPS and environmental sensors.}
    \label{tab:network_infrastructure}
    \begin{tabular}{lccccc}
        \toprule
        Device & RAM [GB] & Cores/Threads [\#] & Storage [TB] & Bandwidth [Gbps] \\
        \midrule
        Eventbuilder & 256 & 32/64 & 4 & 1\,+\,1\,+\,10\,+\,10 \\
        Support PC 1  & 64  & 6/12  & 2 & 1 \\
        Support PC 2  & 64  & 6/12  & 2 & 1\,+\,1\,+\,0.1 \\
        Rootsorter    & 128 & 8/16  & 3 & 1\,+\,1\,+\,10 \\
        Slow Control  & 64  & 6/12  & 2 & 1\,+\,1 \\
        LHS PC        & 16  & 6/12  & 0.25 & 1\,+\,0.1 \\
        Calibration PC & 16 & 6/12 & 1 & 1 \\
        NAS           & 4   & 4/4   & 30 & 10\,+\,10\,+\,2.5\,+\,2.5 \\
        \bottomrule
    \end{tabular}
\end{table*}

\subsection{Environmental Studies of the Electronics}
\label{subsec:grounding_hum}
\begin{figure}[t]
    \centering
    \includegraphics[width=\linewidth]{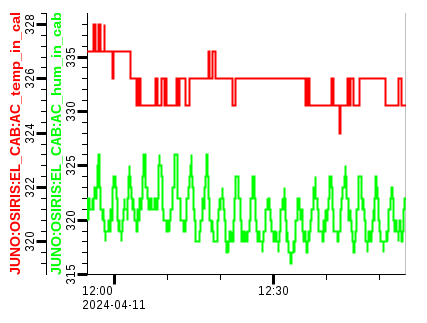}
    \caption{Example of a sensor read out of the cabinet, with temperature in red and rel.\ humidity in green.}
    \label{fig:hum_in_el_cab}
\end{figure}

Several studies have been conducted to measure and consecutively reduce environmental influences on the electronics of OSIRIS as far as possible. In the scope of these measurements two main sources have been identified: grounding and humidity. Since an excessive relative humidity can ultimately damage the hardware beyond repair, several studies including dew point calculations have been done. These studies led to the limits of 70\% rel.\ humidity @ 30\,\textdegree{}C. The humidity is measured at all times at two different points in the electronics cabinet. An example of such a measurement is shown in Fig.~\ref{fig:hum_in_el_cab}. It can be seen that every time the humidity goes down, the AC unit started operation.

Since bad grounding can also heavily influence the performance of the detector a grounding survey has been performed. The standard ground available in the Scintillator Hall had been found to be insufficient for purposes of OSIRIS. Hence, a separate line has been introduced to connect OSIRIS PMT electronics to the clean ground available in the JUNO main detector hall. Even though minor spillage of this clean ground connection was introduced due to the routing through the lab, measurements showed that this clean ground connection was sufficient to operate OSIRIS.

\subsection{Uninterruptible Power Supply (UPS)}
\label{subsec:UPS}
As mentioned in Sect.~\ref{subsec:clean_rooms}, OSIRIS features three different UPS units. Two units are located in the electronics cabinet, whilst the third one is located in the PMT cabinet. All three units are able to provide up to 3\,kW for at least 10 minutes. This time frame was chosen to provide enough time to shutdown the whole system in an orderly manner prohibiting any severe data loss. Each UPS is read out by the slow control and reports any power cut to the system via EPICS. Since the JUNO site is equipped with two large power generators with very fast response time, the power down command is delayed for at least five minutes after a power cut. Buffered by the much larger system, no emergency shutdown of the OSIRIS systems has been necessary during almost 2 years of operation. 
\section{Cleaning strategy}
\label{sec:cleaning}
Due to the high radiopurity requirements of OSIRIS, minimizing all background sources introduced into the detector and liquid systems is of critical importance. Consequently, a comprehensive cleaning strategy was implemented for all components installed in the detector. This approach aimed to remove surface contamination and dust as effectively as possible. The cleaning procedure and the dedicated setup installed at RWTH Aachen~\cite{Cornelius_thesis} are described in this section.

\subsection{Cleanliness Requirements and Setup}
\label{subsec:Cleaning_dem_and_setup}
The surfaces of all detector components were considered to be potentially contaminated with both water-soluble and insoluble substances. The qualification of cleanliness was performed based on the cleanliness of water that was rinsed over the (cleaned) surfaces. This residual water from the cleaning process was tested for particle count and conductivity. For soluble contaminants, the general limit was set to a conductivity of $\leq$ 1\,\textmu{}Scm$^{-1}$. To prevent cross-contamination, the cleaning system was constructed using materials that are highly resistant to ultra-pure water and feature smooth, easy-to-clean surfaces, reducing the risk of false measurements caused by prior contamination.

\begin{figure*}[t]
    \centering
    \includegraphics[width=0.7\linewidth]{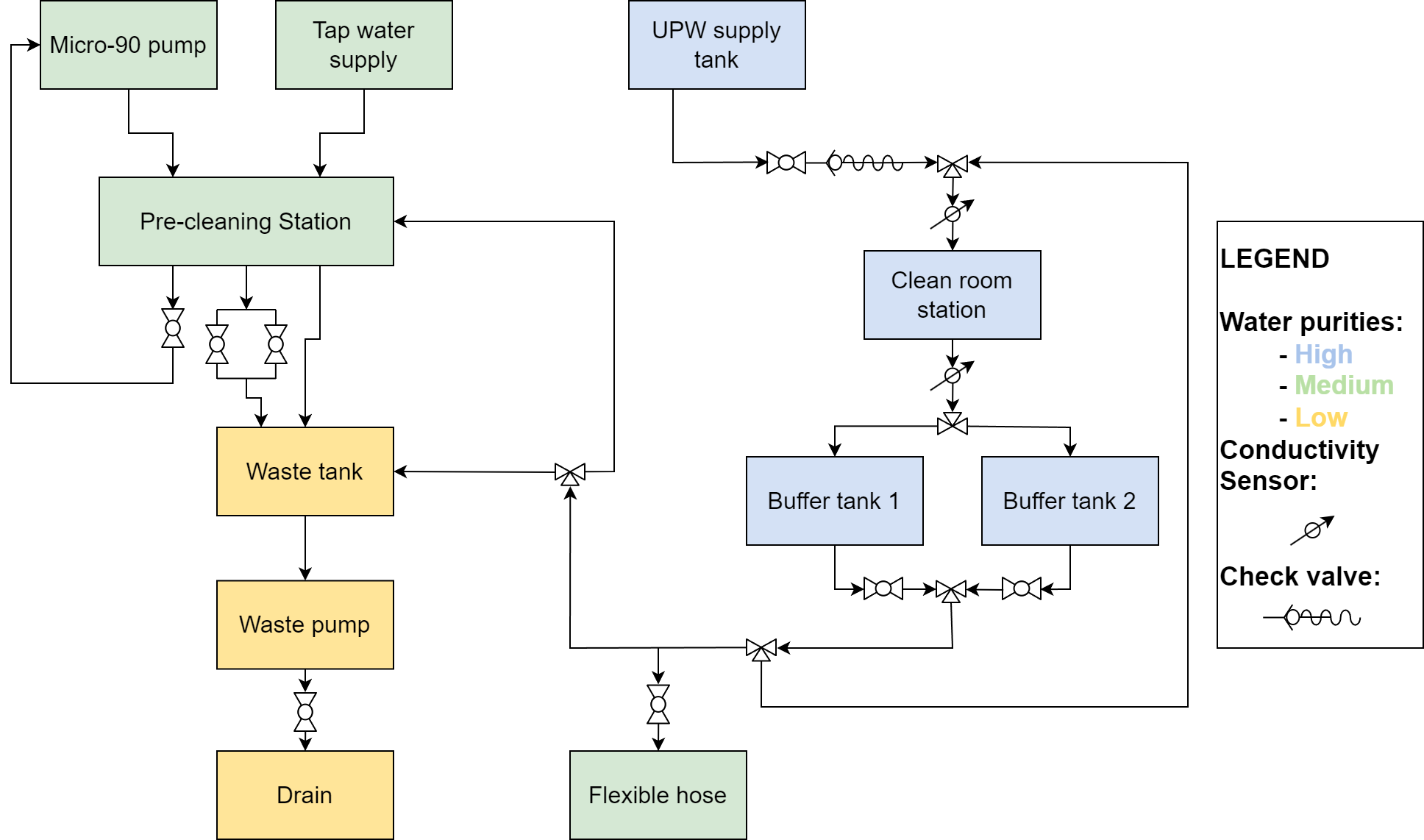}
    \caption{Schematic of the cleaning setup installed at RWTH Aachen. Different water purity levels are indicated (orange: low, green: medium, blue: high), along with key valves, sensors, and outputs. Details can be found in~\cite{Cornelius_thesis}.}
    \label{fig:Cleanlyness_schematic}
\end{figure*}

The water supply, sourced from the ultra-pure water purification plant of a coal power station close to RWTH, was carefully monitored throughout the process from source to drain. A schematic of the water flow and system components is shown in Fig.~\ref{fig:Cleanlyness_schematic}.

\subsection{Cleaning Procedure}
\label{subsec:Cleaning_proc}
All components installed inside the water tank were cleaned at the RWTH Aachen facility. This included PMTs, stainless steel holders for diffusers and sensors, stainless steel ropes supporting the sheets of the optical separation, and all associated screws and fasteners. Additionally, diffuser capsules, PMT fibers, and cables were cleaned using the same protocol. The procedure consisted of the following steps:

\begin{enumerate}[label=(\arabic*)]
    \item Pre-clean each part outside the clean room using the detergent Micro-90 (or an alternative for incompatible materials), followed by thorough rinsing.
    \item Pre-clean small parts (e.g.\ screws, fasteners) in an ultrasonic bath.
    \item Transfer parts through the clean-room lock into the clean room.
    \item Rinse parts inside the clean room until residual water meets specified limits.
    \item If limits cannot be achieved within a reasonable time, repeat steps (1) or (2).
    \item After successful rinsing, dry parts in a drying oven.
    \item Double-bag each part in clean-room bags and seal.
    \item Prepare parts for shipment to China.
\end{enumerate}

\begin{figure}[t]
    \centering
    \includegraphics[width=\linewidth]{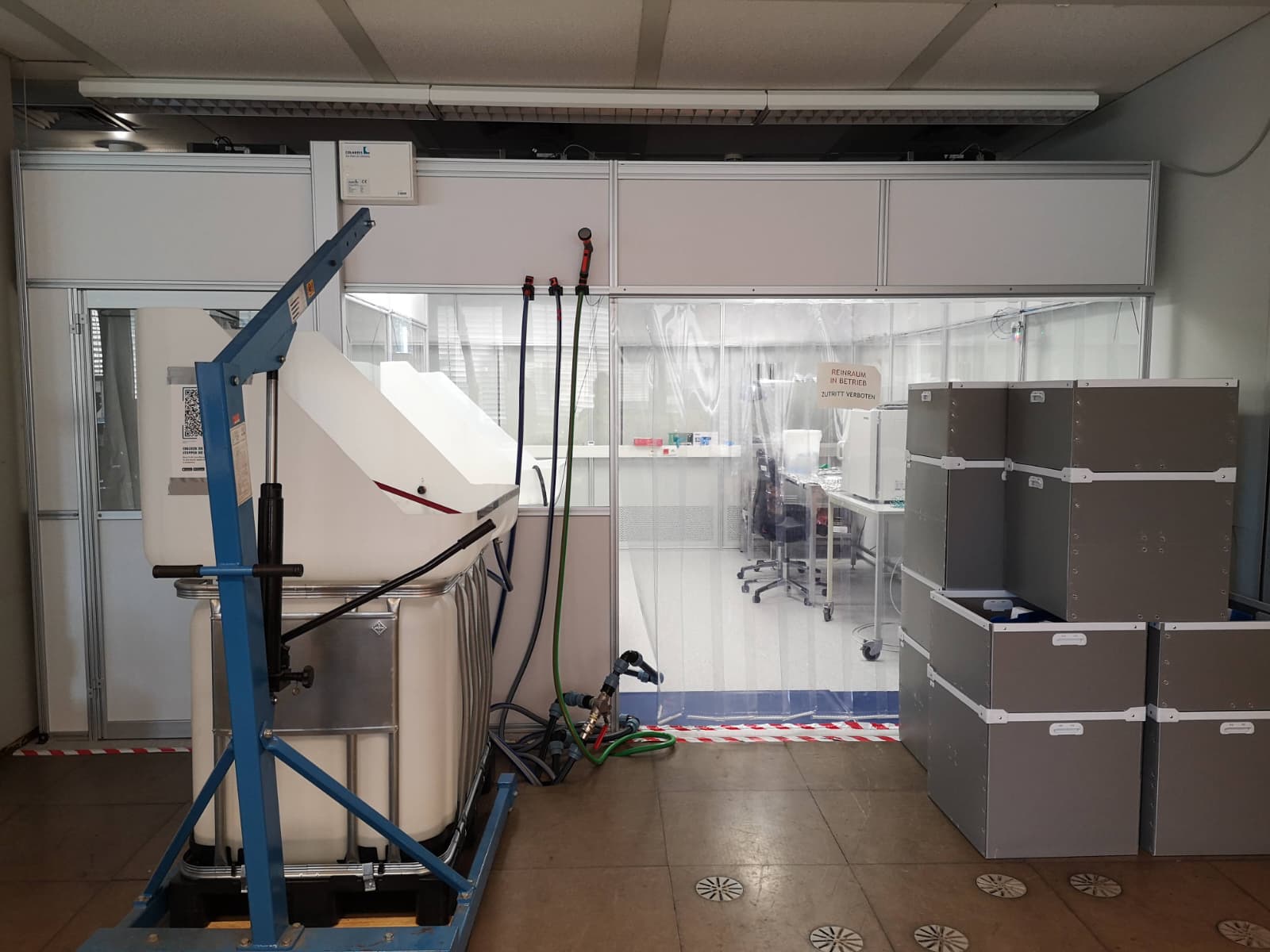}
    \caption{Pre-cleaning station and entrance to the clean-room lock at RWTH Aachen.}
    \label{fig:cleaning_station}
\end{figure}

A photograph of the clean room and pre-cleaning station is shown in Fig.~\ref{fig:cleaning_station}. All components installed in the OSIRIS water tank were cleaned in this facility. Further details on the OSIRIS cleaning strategy can be found in~\cite{Cornelius_thesis}.

\subsection{Cleaning of liquid systems}
All pipes in the LS station (and LS system in general) are made of stainless steel (316L) and manufactured by the company Dockweiler~\cite{dockweiler} with the quality specification of weldtron HE3o. These pipes were electro-polished and have a surface roughness of Ra$_{\mathrm{avg}}$ $\leq$ 0.60\,\textmu{}m and were manufactured oil and grease free. To prevent contamination of the LS by impurities introduced into the pipes during installation or transport, the stations were cleaned after assembly. For this a temporary connection between the water station and the LS station was established and both stations were rinsed with high-purity water. Afterwards, the LS station was flushed with nitrogen to purge the residual water from the system. As a third step, the LS station was then flushed with LS that was regularly tested for its optical properties and only when those were satisfactory the LS flushing stopped.

As for the LS station pipes in the water station (and water system in general) are made of stainless steel manufactured by the company Dockweiler. These pipes were bright finished and have a surface roughness of Ra$_{\mathrm{avg}} \leq$ 0.80\,\textmu{}m. To ensure contaminations during installation or transport of the pipes do not interfere with the detector, the water station was rinsed with HPW before taken into operation. 
\FloatBarrier
\section{Detector performance}
\label{sec:performance}

OSIRIS began operation in March 2024. During the following six months,
efforts focused on characterizing detector background levels and optimizing
operational parameters. After this initial phase, the detector was drained
to remove the thermometer rod from the acrylic vessel (AV) and to patch
internal flanges using low-radioactivity putty. Both measures aimed at
reducing radon backgrounds inside the AV. As a result, the fiducial volume
available for Bi--Po analyses was enlarged, improving sensitivity.

Starting in February 2025, coinciding with the onset of JUNO Central
Detector (CD) filling, OSIRIS processed approximately 20 liquid scintillator
samples (of 3--5 tons each) to monitor background contributions from
different stages of the production chain, thereby identifying potential
contamination sources. However, the repeated introduction of scintillator
with varying radon levels complicated the definition of stable operating
conditions. Consequently, a 2-month uninterrupted period in the summer of
2025 and towards the end of JUNO CD filling was selected as the standard
analysis window. A comprehensive description of the data analysis and
background characterization for this period is provided in
Ref.~\cite{osiris:analysis}.

In this section, we summarize key findings on detector performance:
(i)~maintenance of liquid stratification during scintillator exchange and
after filling (Sect.~\ref{sec:tlayers}); (ii)~observed background levels from
radon and external gamma rays (Sect.~\ref{sec:bg}); and (iii)~muon veto
efficiency (Sect.~\ref{sec:muon}).

\subsection{Temperature layering}
\label{sec:tlayers}

\begin{figure}[t!h]
    \centering
    \includegraphics[width=\linewidth]{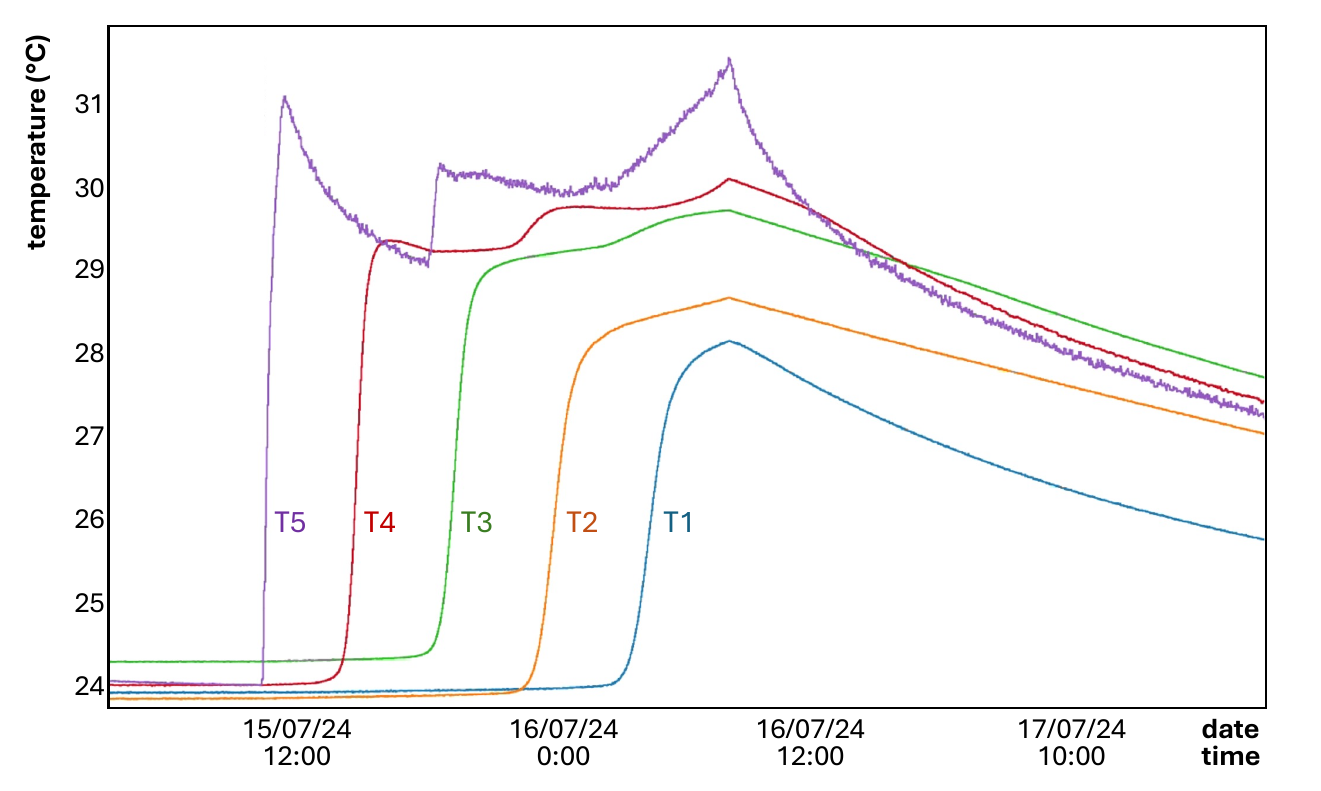}
    \caption{Temperature layering inside the AV during scintillator
        exchange, measured with the thermorod. T1 through T5 denote
        thermometers at increasing heights, from bottom to top.}
    \label{fig:temp_layering}
\end{figure}

To verify the temperature layering inside OSIRIS, a thermorod was installed
inside the AV. It consists of a teflon rod that is attached to the top of
the AV with a flange. This flange doubles as an anchor point for the rod as
well as an exit for cables of five temperature and two critical point
sensors, which were then attached to the thermorod at different heights.
The two critical point sensors were placed at the top and the bottom of the
AV and used to check when a media transition occured (e.g.\ during initial
filling first N$_2$ $\to$ water, then later water $\to$ LS). The layering
was achieved by filling heated scintillator (up to +10\,$^\circ$C) either
by use of the heating bands (Sect.~\ref{sec:LHS/GHS}) or from residual heat
of the JUNO LS Stripping Plant. The heating bands alone were able to
increase the temperature by up to 4\,$^\circ$C at a nominal flowrate of
1\,m$^3$/h. In cases where LS was directly filled from the outlet tank of
the nitrogen stripping plant of JUNO, it was feasible to use pre-heated LS
from the stripping process, which made it possible to establish an even
steeper temperature gradient. The best results for stratification inside
the AV were achieved with a temperature gradient of $\geq5\,^\circ$C.
Fig.~\ref{fig:temp_layering} demonstrates the time stability of the
temperature layering inside the AV. Since filling in this case was done in
several steps, T5 and T4 show several rises before the warm layer
propagates further downwards. After $\sim$18 hours, filling is stopped and
temperatures gradually start to equalize as heat is transferred to the
surrounding water volume.

\subsection{Background levels}
\label{sec:bg}

\begin{figure}[!t]
    \centering
    \includegraphics[width=\linewidth]{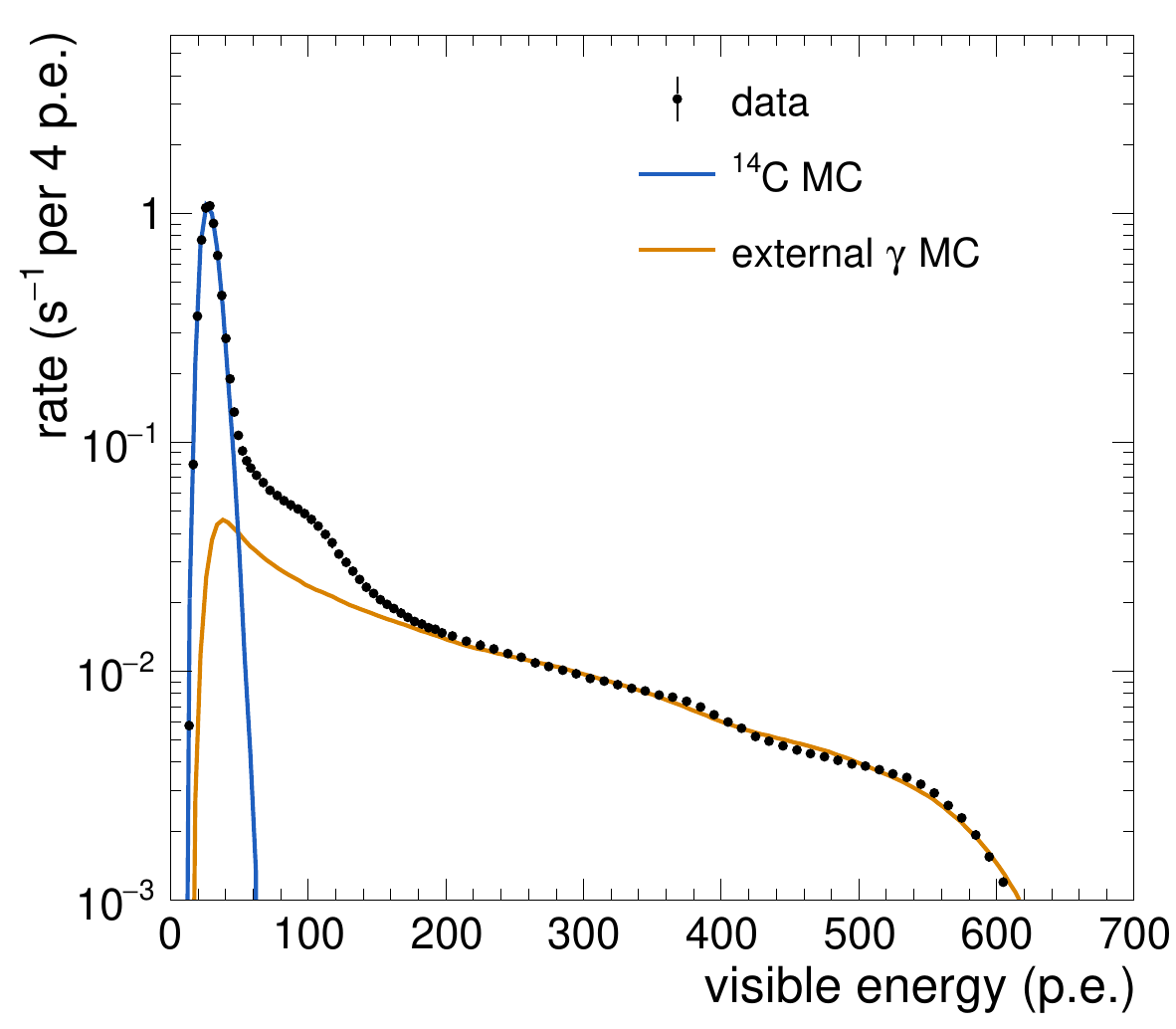}
    \caption{Visible energy
        spectrum of single events for the complete scintillator volume.
        The spectrum is dominated at low energies by the $\beta$-decays of
        $^{14}$C while external $\gamma$-rays are dominating the higher
        energy range. The surplus around 100\,pe is caused by other
        contaminants in the scintillator (e.g. $^{210}$Po).}
    \label{fig:bglevels}
\end{figure}

The assessment of background levels inside the OSIRIS detector is based on
a 5-day data taking period in July 1--5, 2025. This was a period of stable
operation during the JUNO Central Detector filling. The OSIRIS trigger
rate during this measurement period was 6.5\,s$^{-1}$ (negligible
uncertainties). The visible energy spectrum of recorded events is shown in Fig.~\ref{fig:bglevels}, with the energy scale expressed
in photoelectrons (p.e.). The multiplicity trigger threshold at this time
corresponded to 19 PMTs firing. Calibration using radioactive sources
indicates a light yield of approximately 225\,p.e./MeV (Sect.~\ref{sec:Calib})
\cite{osiris:calib}.

Table~\ref{tab:bg} provides an overview of background rate estimates based
on features in the recorded event spectra. The low energy range below
250\,keV ($\sim$55\,p.e.) is dominated by $^{14}$C, which accounts for a
rate of 4.4\,s$^{-1}$. Findings of the detector simulation indicate that
the majority of external $\gamma$-rays interact within 0.5\,m of the AV
surface. Defining a corresponding fiducial volume restricting to a
cylinder of 2\,m height and diameter in the AV center reduces the rate
above 250\,keV to 0.3\,s$^{-1}$ for a volume of 6.3\,m$^3$. Extrapolating
this rate to the full detector volume yields about 1\,s$^{-1}$, leaving an
additional $\sim$1\,s$^{-1}$ attributable to external gamma rays and
surface-related events. This is significantly lower than the design
specification of 5\,s$^{-1}$ for external gamma backgrounds
\cite{Abusleme:2021epjc}. The fiducial volume size quoted here is a
representative value; it is refined for specific analyses (not discussed
in this section).

\begin{table}[b!]
    \centering
    \begin{tabularx}{\linewidth}{Xr}
        \hline
        \textbf{Background regimes} & \textbf{Rate (s$^{-1}$)} \\
        \hline
        $^{14}$C region (below 250\,keV) & 4.4 \\
        External $\gamma$-rays (close to AV surface) & $\sim$1.0 \\
        Fiducial volume (above 250\,keV) & 0.3 \\
        Residual background & $\sim$1.0 \\
        \hline
        \textbf{Total rate} & \textbf{6.5} \\
        \hline
        \end{tabularx}
    \caption{Overview of background rate estimates based on energy ranges
        and AV sub-volumes.}
    \label{tab:bg}
\end{table}

\begin{figure}[t]
    \centering
    \includegraphics[width=\linewidth]{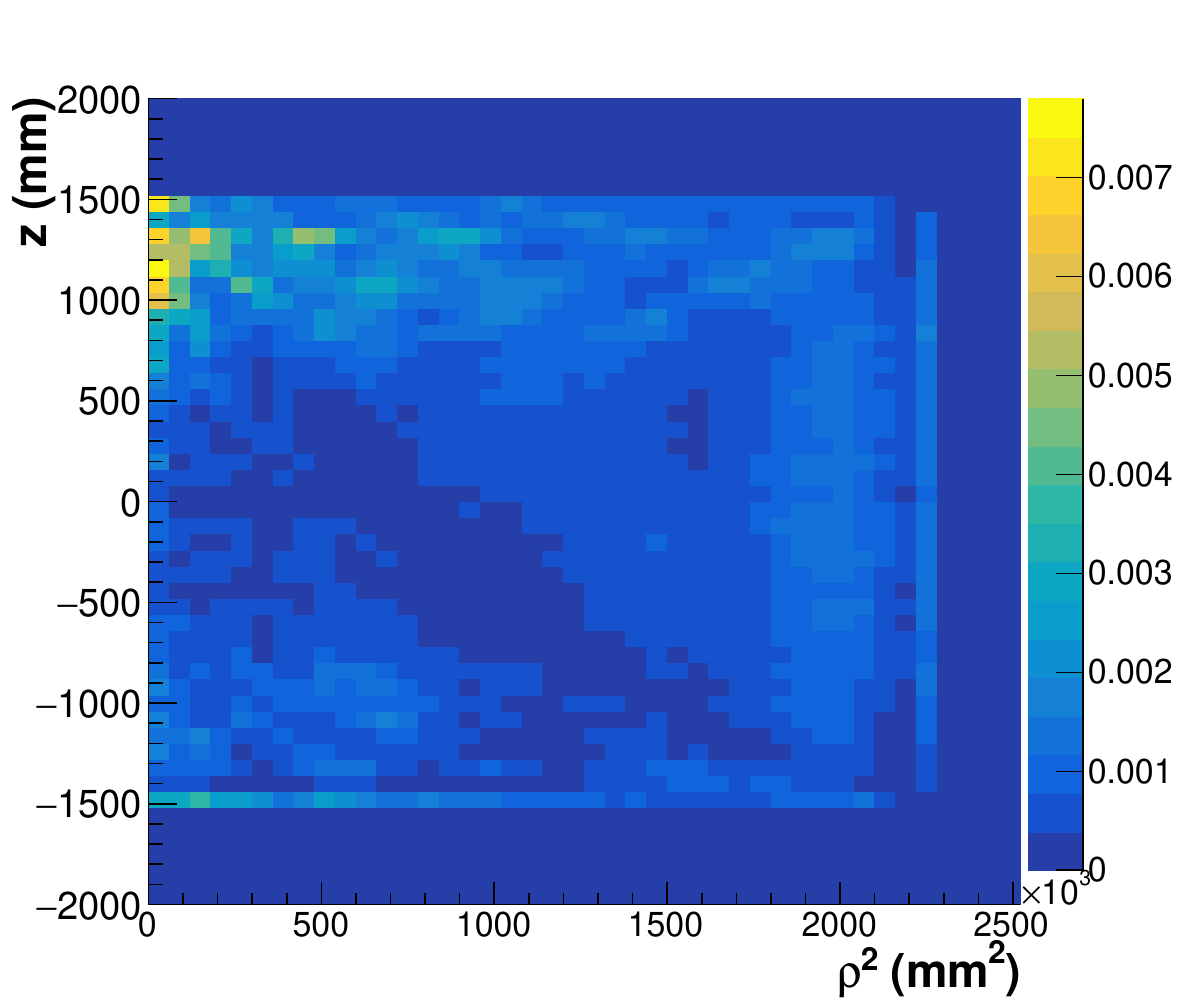}
    \caption{Vertex distribution of single events in the complete scintillator volume. A minimum visible
        energy of 100\,pe (ca. 0.43\,MeV) is required.}
    \label{fig:bgvertices}
\end{figure}

A detailed spatial distribution of events is shown in
Fig.~\ref{fig:bgvertices}. Here, $\rho$ denotes the radial coordinate
relative to the AV's central axis, and $z$ the vertical coordinate along
that axis. Most events cluster near the vessel surface, with a pronounced
excess close to the AV inlet at $\rho = 0\,\text{mm}, z = +1500\,\text{mm}$.
This suggests elevated background levels in that region, likely due to an
increased material budget or localized surface contamination.

A search for fast coincident decays over a longer time window in
June/July 2025 revealed constant rates of $^{214}$Bi--$^{214}$Po
($^{212}$Bi--$^{212}$Po) decays on a level of
\\$\sim$10\,\textmu{}Bq/m$^{3}$ ($\sim$1\,\textmu{}Bq/m$^{3}$). These constant
levels correspond to background levels caused by air leakage and surface
emanation in the detector, and lastly limit the sensitivity of OSIRIS to
both radon and uranium/thorium contaminations in the LS. Corresponding
limits for the latter are of order $10^{-15}$\,Bq/m$^{3}$ for $^{238}$U
and \\$5\times10^{-16}$\,Bq/m$^{3}$ for $^{232}$Th. A detailed analysis is
presented in Ref.~\cite{osiris:analysis}.

\subsection{Muon rate and veto efficiency}
\label{sec:muon}

Cosmic ray muons passing through the detector are primarily identified
using the Cherenkov light generated in the Outer Detector (OD) but can
also be recognized by their high light output in the Inner Detector (ID),
especially if they cross the scintillator volume. Based on optimized
thresholds, muons are defined by the condition that 10 or more PMTs have
been hit in the OD (out of 12 PMTs that can be hit repeatedly).

\begin{figure}[t]
    \centering
    \includegraphics[width=\linewidth]{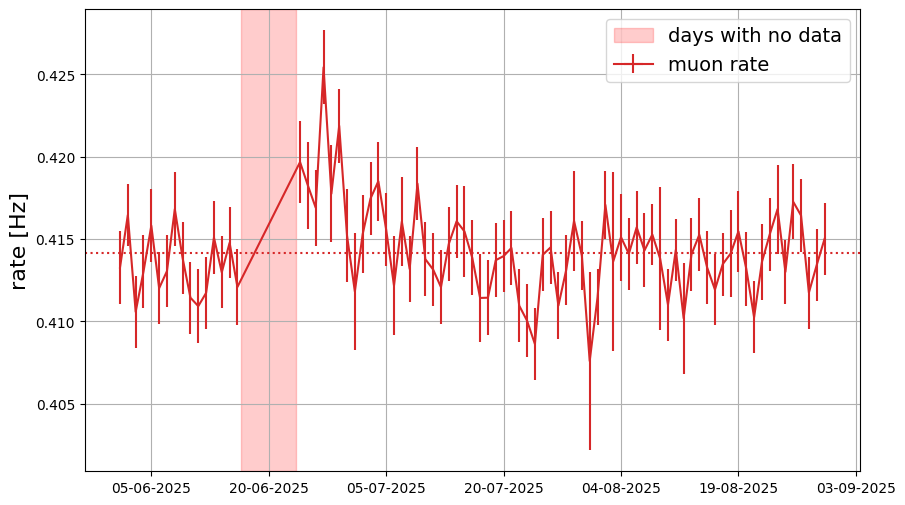}
    \caption{Muon rate observed by the OSIRIS outer detector from June to September 2025.}
    \label{fig:MuonRate}
\end{figure}

Based on this muon definition, the observed muon rates from June to September 2025 were varying between 0.408\,s$^{-1}$ and 0.425\,s$^{-1}$, as shown in Fig.~\ref{fig:MuonRate}. While the statistical uncertainty per run is on the level of $\pm$1\%, the main uncertainty for the average rate of 4.14\,s$^{-1}$  is the systematic uncertainty on the muon tagging efficiency. For comparison, the muon rate predicted by simulations is
0.39\,s$^{-1}$ \cite{Axel_thesis}.

\begin{figure}[ht]
    \centering
    \includegraphics[width=\linewidth]{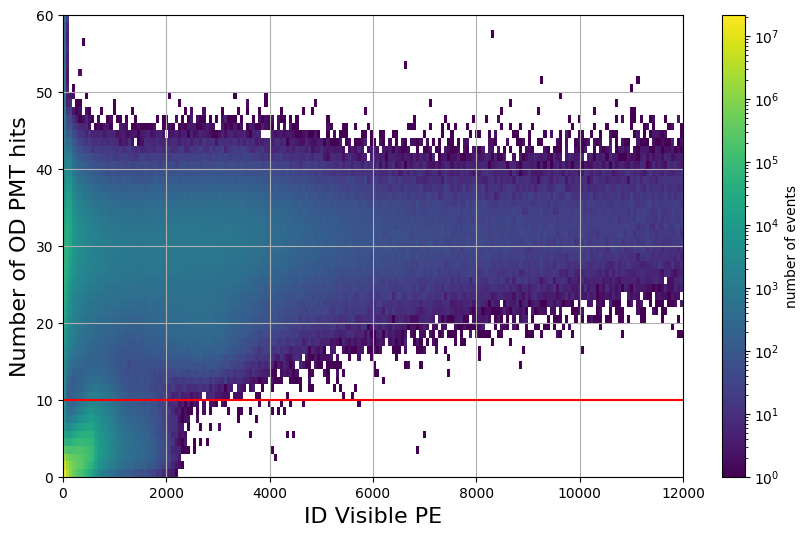}
    \caption{Number of hits in the Outer Detector (OD) PMTs for events in the Inner Detector (ID) visible energy range below $\sim$50\,MeV. The red line marks the identification criterion for muons flagged by the OD.}
    \label{fig:muonhits}
\end{figure}

For muons, the efficiency of the muon tagging can be cross-checked based
on the charge signal observed by the ID PMT array. Fig.~\ref{fig:muonhits}
plots the OD hit multiplicity against the visible energy (in units of
p.e.) recorded in the ID. Two distinctive populations (below and above an
OD hit multiplicity of 10) are visible, the lower associated with
point-like scintillation events, the upper with muons (including muons
crossing the water). Based on vertical projections of the muon band, the
potential leakage into the region of scintillation events can be
estimated based on the tail of these distributions. Choosing thresholds at
1,250\,p.e. (5\,MeV) and 5,000\,p.e. (20\,MeV), the corresponding tail
contributions are $2\times10^{-4}$ and $5\times10^{-5}$ respectively.
This can be translated to a muon tagging efficiency of $>$99.98\% for
scintillator muons.

Note that veto efficiency quoted above applies to muons crossing the
scintillator volume; for muons whose tracks only clip the outer Water
Tank, the OD multiplicity tag efficiency is expected to be lower, and
such muons may not be fully accounted for.
\FloatBarrier 
\section*{Acknowledgements}
We are grateful for the ongoing cooperation from the China General Nuclear Power Group and the Taishan Nuclear Power Joint Venture Co. Ltd.
This work was supported in part by: 
the Chinese Academy of Sciences, 
the National Key R\&D Program of China, 
the People's Government of Guangdong Province,
the New Cornerstone Science Foundation, 
and the Tsung--Dao Lee Institute of Shanghai Jiao Tong University in China.
We appreciate the contributions from 
the Institut National de Physique Nucl\'eaire et de Physique des Particules (IN2P3) in France, 
the Istituto Nazionale di Fisica Nucleare (INFN) in Italy, 
the Fonds de la Recherche Scientifique (F.R.S.--FNRS) and the Institut Interuniversitaire des Sciences Nucl\'eaires (IISN) in Belgium, 
the European Structural and Investment Funds, 
the Czech Ministry of Education, Youth and Sports and the Charles University Research Center in Czech Republic, 
the Deutsche Forschungsgemeinschaft (DFG), the Helmholtz Association, and the Cluster of Excellence PRISMA++ in Germany, 
the Joint Institute for Nuclear Research (JINR), 
the Slovak Research and Development Agency in the Slovak Republic, 
the MOST and MOE in Taipei, 
the Program Management Unit for Human Resources \& Institutional Development, Research and Innovation, Chulalongkorn University, and Suranaree University of Technology in Thailand, 
the Science and Technology Facilities Council (STFC) in the United Kingdom, 
and the University of California at Irvine and the National Science Foundation (NSF) in the United States.
We also acknowledge the computing resources provided by the Chinese Academy of Sciences, IN2P3, INFN, and JINR, which are essential for data processing and analysis within the JUNO Collaboration.

\backmatter

\bibliography{biblio.bib}
\end{document}